\documentclass[aps, prd, twocolumn, superscriptaddress, floatfix, longbibliography, nofootinbib, bibnotes]{revtex4-2}
\pdfoutput=1
\usepackage{amsmath}
\usepackage{amssymb}
\usepackage{graphicx}
\usepackage{booktabs}
\usepackage{multirow}
\usepackage{array}
\newcolumntype{L}[1]{>{\raggedright\arraybackslash}p{#1}}
\usepackage{placeins}

\usepackage[colorlinks=true,breaklinks=true]{hyperref}
\usepackage[dvipsnames]{xcolor}
\definecolor{darkred}{rgb}{0.5,0,0}
\definecolor{darkblue}{rgb}{0,0,0.5}
\definecolor{firebrick}{rgb}{0.75,0.125,0.125}
\definecolor{darkgreen}{rgb}{0,0.5,0}
\hypersetup{urlcolor=darkblue,
	    citecolor=darkgreen,
	    linkcolor=firebrick}

\usepackage{orcidlink}
\usepackage{fontawesome5}
\newcommand{\repourl}{https://github.com/mbustama/nu-source-flavor-composition}

\graphicspath{{figures/}}

\newcommand{\ie}{{\it i.e.}}

\newcommand{\eg}{{\it e.g.}}

\newcommand{\eq}{Eq.}

\newcommand{\fig}{Fig.}

\providecommand{\Ref}{}
\AtBeginDocument{\renewcommand{\Ref}{Ref.}}
\newcommand{\Refs}{Refs.}

\newcommand{\equ}[1]{\eq~(\ref{equ:#1})}
\newcommand{\figu}[1]{\fig~\ref{fig:#1}}

\newcommand{\fE}[1]{f_{#1,\oplus}}
\newcommand{\fS}[1]{f_{#1,{\rm S}}}

\begin{document}

\title{Measuring the flavor composition of high-energy astrophysical neutrino sources\,\href{\repourl}{\faGithub}}

\author{Mauricio Bustamante\,\orcidlink{0000-0001-6923-0865}}
\email{mbustamante@nbi.ku.dk}
\affiliation{Niels Bohr International Academy, Niels Bohr Institute,\\University of Copenhagen, 2100 Copenhagen, Denmark}

% \date{\today}
\date{December 1, 2026}

\begin{abstract}
The flavor composition of TeV--PeV astrophysical neutrinos reveals how their sources make them: in pion decays, in pion decays whose muons lose their energy in strong magnetic fields before decaying (muon damping), or in neutron decays.
So far, it has been measured only in the diffuse flux, an average over sources of unknown kinds, numbers, and redshifts.
We present the first detailed forecast of this measurement for individual sources, steady or flaring, by IceCube and seven telescopes under construction or planned.
The difficulty lies in showers, made mostly by $\nu_e$ and $\nu_\tau$: they are few and, with poorly measured directions, outnumbered by atmospheric background.
Once complete, IceCube, KM3NeT/ARCA, and Baikal-GVD, the three telescopes now taking data, would rule out neutron decay at 95\% confidence level only for a flare far brighter than that of blazar TXS~0506+056 in 2014--15.
All eight telescopes together would rule it out for the 2014--15 flare itself, for a stack of four Seyfert galaxies, and, with fainter showers selected in most water telescopes, for Seyfert galaxy NGC~1068.
Ruling out muon damping would require a flare roughly four times as bright, or many sources stacked.
A flare could also measure the magnetic field of its source.
Such measurements call for joint analyses across telescopes and for shower selections down to a few TeV.
\end{abstract}

\maketitle

%%%%%%%%%%%%%%%%%%%%%%%%%%%%%%%%%%%%%%%%%%%%%%%%%%%%%%%%
%%%%%%%%%%%%%%%%%%%%%%%%%%%%%%%%%%%%%%%%%%%%%%%%%%%%%%%%
\section{Introduction}
\label{sec:introduction}

How do astrophysical sources make high-energy neutrinos?
The neutrinos are thought to come from the decays of charged pions made by cosmic rays accelerated in the sources~\cite{Ackermann:2019ows, Ackermann:2022rqc}, but the physical conditions under which this happens, such as the strength of the magnetic field, are not known.
The flavor composition of the neutrinos, \ie, the shares of $\nu_e$, $\nu_\mu$, and $\nu_\tau$ among them, tests this origin and probes these conditions.

Pion decays yield two $\nu_\mu$ for every $\nu_e$ and no $\nu_\tau$.
If a strong magnetic field makes the muons from these decays lose energy before decaying, only the $\nu_\mu$ remain at high energies~\cite{Rachen:1998fd, Kashti:2005qa, Kachelriess:2006ksy, Lipari:2007su, Kachelriess:2007tr, Hummer:2010ai}; neutron decays yield only $\nu_e$~\cite{Anchordoqui:2003vc}.
Neutrino oscillations change the flavor composition on the way to Earth, but the three cases still arrive with different compositions~\cite{Learned:1994wg, Bustamante:2015waa}.
Therefore, measuring the composition at Earth tells how the neutrinos were made and, possibly, how strong the magnetic field of the source is~\cite{Bustamante:2019sdb, Song:2020nfh, Bustamante:2020bxp}.

%%%%%%%%%%%%%%%%%%%%%%%%%%%%%%%%%%%%%%%%%%%%%%%%%%%%%%%%
\begin{figure*}[t]
  \centering
  \includegraphics[width=\textwidth]{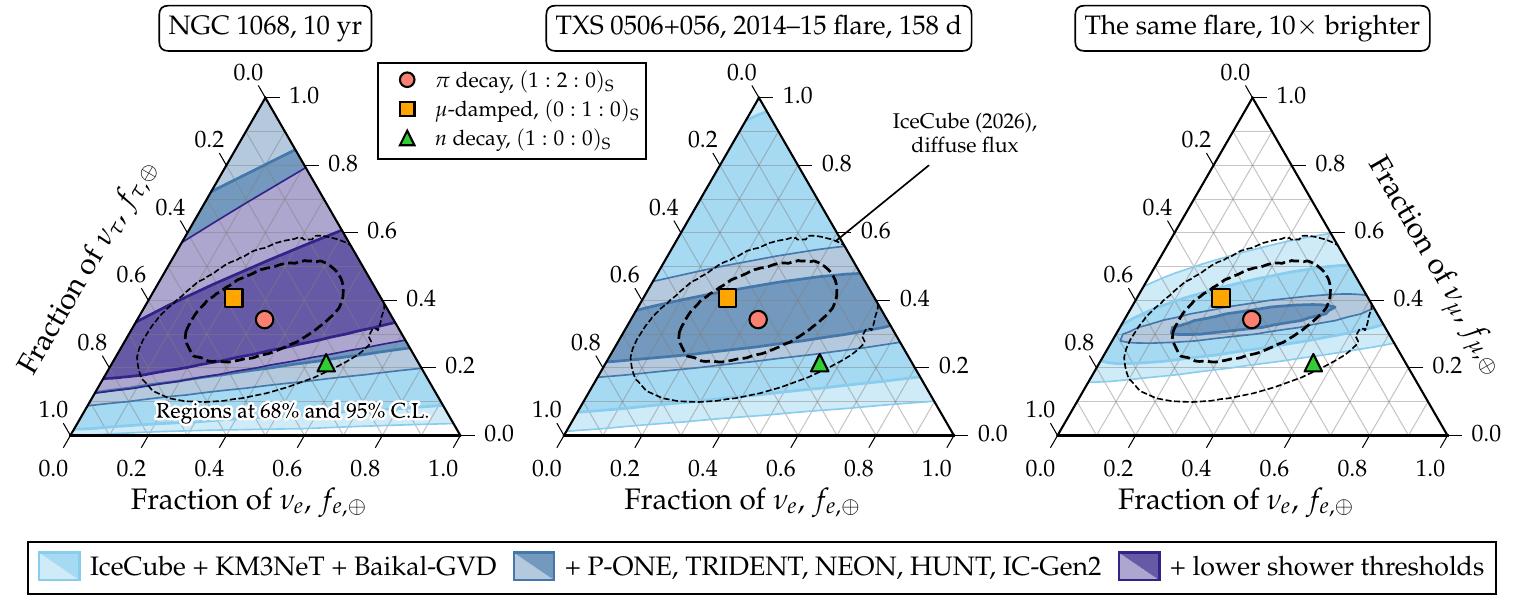}
  \caption{\label{fig:money_plot}\textbf{\textit{Flavor composition at Earth that combined neutrino telescopes could measure from a steady source and from a flare.}}
  For a true pion-decay composition and every systematic uncertainty.
  The dashed contours are IceCube's measurement from 11.4 years of data~\cite{IceCube:2025ole}.
  For NGC~1068, only the lower shower thresholds of Sec.~\ref{sec:results_threshold}, between 2.3 and 10~TeV depending on the telescope, rule out neutrino production via neutron decay at 95\%~C.L.
  For the 2014--15 flare of TXS~0506+056, all eight telescopes rule it out with the published thresholds.
  Ten times brighter, the flare lets all eight rule out production with muon-damped pion decay too and the existing telescopes alone rule out neutron decay.}
\end{figure*}
%%%%%%%%%%%%%%%%%%%%%%%%%%%%%%%%%%%%%%%%%%%%%%%%%%%%%%%%

So far, every measurement of the flavor composition has used the diffuse flux of high-energy neutrinos~\cite{IceCube:2013low, IceCube:2013cdw}, which adds up the neutrinos from all sources~\cite{Mena:2014sja, Palladino:2015zua, IceCube:2015gsk, IceCube:2015rro, IceCube:2020fpi, IceCube:2024nhk, IceCube:2025ole}.
As a result, what these measurements reveal about neutrino production is an average over the population of sources~\cite{Bustamante:2019sdb, Song:2020nfh}.
This average depends on largely unknown properties of the population: which kinds of sources contribute, how many of them there are, and how they are distributed in redshift.
Redshift matters because sources at different distances move the energy at which a composition changes to different observed energies, blurring the change in the diffuse flux.
Measuring the flavor composition of one identified source bypasses these unknowns about the population.

Such sources are now within reach.
IceCube has found evidence that the active galaxy NGC~1068 emits neutrinos~\cite{IceCube:2019cia, IceCube:2022der, IceCube:2025gdd}, as do other Seyfert galaxies bright in X-rays~\cite{IceCube:2025gdd}.
It has also seen neutrinos from the blazar TXS~0506+056, both a single high-energy neutrino during a gamma-ray flare in 2017~\cite{IceCube:2018dnn} and an excess of neutrinos over several months in 2014--15~\cite{IceCube:2018cha}.
How NGC~1068 makes its neutrinos is debated~\cite{Murase:2019vdl, Inoue:2019yfs, Kheirandish:2021wkm, Fiorillo:2023dts, Hooper:2023ssc}.
A magnetic field of about $10^7$~G in its corona, strong enough for pions and muons to lose energy before decaying, can explain the steeply falling spectrum that IceCube measures~\cite{Blanco:2025zqo}.
Alternatively, its neutrinos could come from neutron decays in a jet~\cite{Yasuda:2024fvc}, which \Refs~\cite{Das:2024vug, Das:2026rwt} find unlikely.
Both proposals point to the flavor composition as a test~\cite{Blanco:2025zqo, Yasuda:2024fvc}.

Measuring the flavor composition of a single source is, however, much harder than detecting it.
Neutrino telescopes see mainly two kinds of events: tracks, the long trails of light left by muons made in $\nu_\mu$ interactions, and showers, compact bursts of light made by $\nu_e$ and $\nu_\tau$, as well as by the neutral-current interactions of all three flavors.
IceCube found these sources with tracks, whose directions it measures to about a degree.
Since tracks come almost only from $\nu_\mu$, they fix the $\nu_\mu$ fraction but cannot tell $\nu_e$ from $\nu_\tau$.
Measuring these two flavors takes showers and double cascades, a first shower from the interaction of a $\nu_\tau$ followed by a second from the decay of the tau~\cite{Learned:1994wg, MammenAbraham:2022xoc}.
A source yields few showers, because each must start inside the telescope and, in most telescopes, deposit several TeV to be selected.
Showers also point less precisely, with directions uncertain by several degrees in ice, where light scatters strongly, and by less in water~\cite{Sudoh:2023qrz}.
The region kept around the source must be wider, admitting more background, mostly showers from atmospheric neutrinos, made by cosmic rays.

Several neutrino telescopes in water and in ice are under construction or planned: KM3NeT/ARCA~\cite{KM3Net:2016zxf, KM3NeT:2024paj}, Baikal-GVD~\cite{Baikal-GVD:2020irv}, P-ONE~\cite{P-ONE:2020ljt}, TRIDENT~\cite{TRIDENT:2022hql}, NEON~\cite{Zhang:2024slv}, HUNT~\cite{Huang:2023mzt}, and IceCube-Gen2~\cite{IceCube-Gen2:2020qha, IceCube-Gen2:TDR}.
Whether, combined with IceCube, they would detect enough showers from a source to measure its flavor composition is unknown~\cite{Schumacher:2025qca}.
For NGC~1068, \Ref~\cite{Blanco:2025zqo} estimated that testing its scenario in this way would require a telescope much larger than IceCube or KM3NeT.
Earlier studies addressed the flavor of neutrinos on large angular scales~\cite{Telalovic:2023tcb, Telalovic:2025xor}, from the Milky Way~\cite{Bustamante:2026knw}, and, as a test of new physics, from identified sources assumed to yield many events~\cite{Brdar:2018tce}.
Others studied the use of showers to discover sources~\cite{Sudoh:2023qrz, Morton-Blake:2025vpp}, which ANTARES and IceCube have used in source searches~\cite{ANTARES:2017dda, IceCube:2019lzm}.
Flavor measurements have also been forecast for the diffuse flux in IceCube-Gen2~\cite{IceCube-Gen2:2023rds} and for ultra-high-energy neutrinos, by one or multiple telescopes~\cite{Coleman:2024scd, Testagrossa:2023ukh, Burgos-Mondejar:2026ikk}.

We make the first detailed forecast of how well IceCube and these telescopes, alone and combined, could measure the flavor composition of individual sources once they are discovered, and of what that would take.
Our aim is not to discover sources, with tracks or showers, but to learn how they make their neutrinos.
We study NGC~1068, a steady-state analog of TXS~0506+056, the 2014--15 flare of TXS~0506+056, brighter and shorter versions of that flare, and stacks of sources.
We build each telescope from IceCube's public detector responses, moved to its site and scaled to its size, complete it with what its collaboration has published, and check it against its published performance.
Our forecasts include backgrounds and systematic uncertainties, with each source normalized to the events that IceCube attributes to it.

Figure~\ref{fig:money_plot} shows the flavor composition at Earth, \ie, the fractions $\fE{e}$, $\fE{\mu}$, and $\fE{\tau}$ of each flavor, that the telescopes could measure from NGC~1068 in ten years and from the 2014--15 flare of TXS~0506+056, as observed and ten times brighter.
We assume that their neutrinos come from pion decays, which make $\nu_e$, $\nu_\mu$, and $\nu_\tau$ in the ratio $(1:2:0)_{\rm S}$ at the source, and show what muon damping, $(0:1:0)_{\rm S}$, and neutron decay, $(1:0:0)_{\rm S}$, would yield.
The allowed regions stretch along lines of nearly constant $\fE{\mu}$, because the numbers of tracks and showers set the fraction of $\nu_\mu$, but $\nu_e$ and $\nu_\tau$, which both make showers, look alike.
For comparison, the figure also shows the flavor composition of the diffuse flux as IceCube has measured it~\cite{IceCube:2025ole}.
With all eight telescopes, the $\nu_\mu$ fraction of the 2014--15 flare would be measured about as precisely as that of the diffuse flux today, but that of NGC~1068 would not.
\textbf{We find that measuring the flavor composition of an individual source will need the planned telescopes combined, with either showers detected down to a few TeV or brighter sources.}

With all eight telescopes, the neutrinos from NGC~1068 would rule out neutron decay at 95\% confidence level (C.L.) only if most water telescopes detected showers down to about 3~TeV, less than half of what their current published selections require.
The 2014--15 flare of TXS~0506+056 and a stack of four Seyfert galaxies (Sec.~\ref{sec:results_stacks}) rule it out already with the published selections.
Telling muon damping apart from pion decay takes a flare about four times brighter or a population of flares.
For the flare, the same measurement also bounds the share of $\nu_e$ made at the source and, if the muons there cool, the strength of its magnetic field.

Sections~\ref{sec:flavor}--\ref{sec:summary} present, in turn, the flavor composition at the source and at Earth, how the telescopes measure it, the sources that we study, the statistical method, the results, and a summary.
The appendices hold the responses of the telescopes (Appendices~\ref{app:responses} and~\ref{app:telescopes}), the backgrounds and systematic uncertainties (Appendix~\ref{app:systematics}), statistical details (Appendix~\ref{app:statistics}), synchrotron cooling (Appendix~\ref{app:cooling}), and further results (Appendix~\ref{app:further}).
A public repository~\cite{NuSourceFlavorRepo} holds every figure of this paper, with its data and the notebooks that make it.

%%%%%%%%%%%%%%%%%%%%%%%%%%%%%%%%%%%%%%%%%%%%%%%%%%%%%%%%
\begin{figure*}[t]
  \centering
  \includegraphics[width=\textwidth]{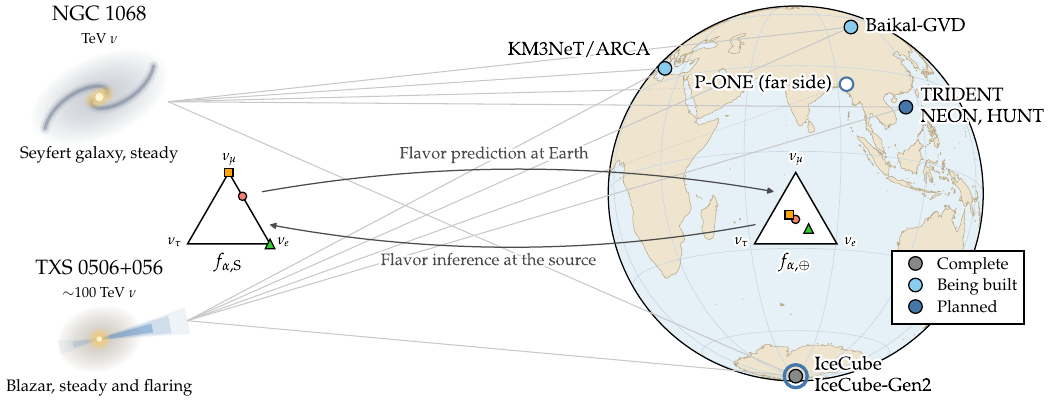}
  \caption{\label{fig:schematic}\textbf{\textit{Sources, flavor compositions, and telescopes.}}
  Neutrinos from NGC~1068 and from TXS~0506+056 reach every telescope.
  Their flavor composition at the source, $\fS{\alpha}$, shown for the three benchmarks (markers as in \figu{money_plot}), becomes, after oscillations, the composition at Earth, $\fE{\alpha}$, which the telescopes measure.
  In the opposite direction, we infer from $\fE{\alpha}$ only the $\nu_e$ fraction at the source, $\fS{e}$, assuming that the source makes no $\nu_\tau$ (Sec.~\ref{sec:results_sources}).
  The energies are typical of the neutrinos detected from each source.
  Not to scale.
  See Secs.~\ref{sec:flavor} and~\ref{sec:detection} for details.}
\end{figure*}
%%%%%%%%%%%%%%%%%%%%%%%%%%%%%%%%%%%%%%%%%%%%%%%%%%%%%%%%

%%%%%%%%%%%%%%%%%%%%%%%%%%%%%%%%%%%%%%%%%%%%%%%%%%%%%%%%
%%%%%%%%%%%%%%%%%%%%%%%%%%%%%%%%%%%%%%%%%%%%%%%%%%%%%%%%
\section{Flavor at the source and at Earth}
\label{sec:flavor}

High-energy neutrinos are thought to be made where cosmic rays, accelerated inside a source, interact with the gas or the photons around them, making charged pions~\cite{Kelner:2006tc, Kelner:2008ke}.
The decays $\pi^+ \to \mu^+ + \nu_\mu$ and $\mu^+ \to e^+ + \nu_e + \bar\nu_\mu$, and their charge-conjugates, give two $\nu_\mu$ per $\nu_e$, adding neutrinos and antineutrinos.
We add them throughout, since telescopes cannot tell them apart, except through the Glashow resonance, which only $\bar\nu_e$ trigger~\cite{Glashow:1960zz, IceCube:2021rpz, Liu:2023lxz}.
(We take the two in equal numbers, as do the telescope responses that we use.)
The flavor composition at the source, \ie, the fraction of neutrinos of each flavor, is then $(\fS{e}, \fS{\mu}, \fS{\tau}) = (1/3, 2/3, 0)$, a case that we call \textit{pion decay}.
If the muons radiate most of their energy away  via synchrotron emission in the source's magnetic field before decaying, their neutrinos end up at low energies.
At high energies, only the $\nu_\mu$ made directly in pion decays remain, giving the \textit{muon-damped} composition, $(0,1,0)_{\rm S}$~\cite{Kashti:2005qa}.
If the neutrinos come instead from \textit{neutron decay}, $n \to p + e^- + \bar\nu_e$, the composition is $(1,0,0)_{\rm S}$~\cite{Anchordoqui:2003vc}.
We use these three compositions as benchmarks, each the same at all energies except in our study of cooling below.

Neutrinos are made and detected in flavor states, each a superposition of three mass states, $\nu_1$, $\nu_2$, and $\nu_3$, weighted by elements of the Pontecorvo-Maki-Nakagawa-Sakata matrix, $U$~\cite{Pontecorvo:1957qd, Maki:1962mu}.
Since their masses differ, the flavor of a neutrino oscillates as it travels.
At 100~TeV, a full oscillation spans at most $10^{-4}$~pc, far shorter than the Mpc to Gpc distances to our sources.
Over such distances, the flavor changes too rapidly with energy for any telescope to resolve the oscillations~\cite{Learned:1994wg, Athar:2000yw}.
The telescopes measure only the average probability that a $\nu_\alpha$ made at the source reaches Earth as a $\nu_\beta$,
\begin{equation}
  \label{equ:prob}
  P_{\alpha\beta} = \sum_{i=1}^{3} |U_{\alpha i}|^2 |U_{\beta i}|^2 .
\end{equation}
The flavor composition at Earth is then
\begin{equation}
  \label{equ:earth}
  \fE{\beta} = \sum_{\alpha=e,\mu,\tau} P_{\alpha\beta}\, \fS{\alpha} .
\end{equation}
The matrix $U$ depends on three mixing angles and one CP-violation phase, which oscillation experiments constrain.
We fix them at the best fit of the global analysis NuFIT~6.1, in its version that includes the Super-Kamiokande atmospheric data~\cite{Esteban:2024eli, NuFIT61}, assuming normal neutrino mass ordering, in which $\nu_3$ is the heaviest.
This assumes that the mixing measured below 1~TeV holds at astrophysical energies (which the flavor composition of the diffuse flux can test~\cite{Bustamante:2010nq, Arguelles:2022tki, Bustamante:2026aur, Bustamante:2026zst, Bustamante:2026fxa}).

With the best-fit mixing parameters, pion decay yields $(\fE{e}, \fE{\mu}, \fE{\tau}) \approx (0.33, 0.34, 0.33)$ at Earth; muon damping, $(0.22, 0.41, 0.38)$; and neutron decay, $(0.55, 0.22, 0.24)$.
Figure~\ref{fig:money_plot} shows them in the flavor triangle.
Within the present 68\%~C.L. uncertainties of the mixing parameters, which blur the flavor composition at Earth~\cite{Pakvasa:2007dc, Bustamante:2015waa}, each flavor fraction of these compositions moves by up to 0.05 from the best fit, comparable to the separation between pion decay and muon damping.
By the time each telescope has collected the ten years of data that our forecasts assume, JUNO~\cite{JUNO:2015zny}, DUNE~\cite{DUNE:2020ypp}, and Hyper-Kamiokande~\cite{Hyper-Kamiokande:2018ofw} are expected to measure the mixing parameters precisely enough~\cite{Song:2020nfh} to reduce this shift below 0.01, about a tenth of that separation.

All three benchmarks belong to the family of source compositions that contain no $\nu_\tau$, \mbox{$(\fS{e},\,1-\fS{e},\,0)$}, labeled by their $\nu_e$ fraction.
For these, \equ{earth} gives
\begin{equation}
  \label{equ:line}
  \boldsymbol{f}_\oplus = (1-\fS{e})\,\boldsymbol{f}_\oplus^{\,\mu\text{-damped}} + \fS{e}\,\boldsymbol{f}_\oplus^{\,n\text{-decay}} ,
\end{equation}
where $\boldsymbol{f}_\oplus \equiv (\fE{e}, \fE{\mu}, \fE{\tau})$ and the superscripts denote the muon-damped and neutron-decay compositions at Earth.
Because \equ{earth} is linear in the source composition, the family maps onto the segment of the flavor triangle that joins these two compositions, with pion decay one third of the way along it, at $\fS{e} = 1/3$.
Conversely, a composition measured close to the segment can be translated into a value of $\fS{e}$~\cite{Esmaili:2009dz, Choubey:2009jq, Bustamante:2019sdb}, as we do in Sec.~\ref{sec:results_sources}.
Muon damping is the harder benchmark to rule out, because it lies closer to pion decay.

Figure~\ref{fig:schematic} shows how the flavor composition at the source connects to what the telescopes measure.
Neutrinos from NGC~1068 and TXS~0506+056, the sources that we study (Sec.~\ref{sec:sources}), reach the eight telescopes that we consider, spread over the globe (Sec.~\ref{sec:detection}).
On the way, oscillations bring the three benchmark compositions close together, near the center of the flavor triangle, as \equ{earth} predicts.
From the composition measured at Earth, we infer the $\nu_e$ fraction at the source by inverting \equ{line}, which holds for sources that make no $\nu_\tau$.

Synchrotron cooling makes the flavor composition change with energy~\cite{Kashti:2005qa, Lipari:2007su, Hummer:2010ai, Baerwald:2010fk, Winter:2026fmg}.
In a magnetic field $B$, the time that a charged particle takes to radiate away its energy shrinks with energy, while its decay time, lengthened by time dilation, grows.
Above a critical energy, the particle loses most of its energy before it decays.
For muons, this critical energy is
\begin{equation}
  \label{equ:ecrit}
    E_{c,\mu} = \left(\frac{6\pi\,m_\mu^5}{\sigma_{\rm T}\,m_e^2 \,\tau_\mu B^2}\right)^{1/2}
    \simeq 6\times10^{9}~{\rm GeV}\left(\frac{B}{{\rm G}}\right)^{-1} ,
\end{equation}
where $m_\mu$ and $\tau_\mu$ are the muon mass and lifetime, $m_e$ the electron mass, and $\sigma_{\rm T}$ the Thomson cross section~\cite{ParticleDataGroup:2024cfk}.
Pions and kaons, heavier and shorter-lived, cool only at energies 18 and 630 times higher.
Since each neutrino from muon decay takes about a third of the muon energy, these neutrinos vanish above $E_c = E_{c,\mu}/3 \simeq 2\times10^9~{\rm GeV}\,(B/{\rm G})^{-1}$, where the composition changes from pion decay to muon damping.
At still higher energies, the cooling of pions also steepens the neutrino energy spectrum~\cite{Blanco:2025zqo}.
Thus, a measurement of $E_c$ is a measurement of $B$~\cite{Bustamante:2020bxp}.
For NGC~1068, the field of about $10^7$~G proposed in \Ref~\cite{Blanco:2025zqo} places $E_c \approx 0.2$~TeV, so that its TeV neutrinos would be muon-damped.
Appendix~\ref{app:cooling} describes our model of cooling.

%%%%%%%%%%%%%%%%%%%%%%%%%%%%%%%%%%%%%%%%%%%%%%%%%%%%%%%%
%%%%%%%%%%%%%%%%%%%%%%%%%%%%%%%%%%%%%%%%%%%%%%%%%%%%%%%%
\section{Seeing flavor from one source}
\label{sec:detection}

%%%%%%%%%%%%%%%%%%%%%%%%%%%%%%%%%%%%%%%%%%%%%%%%%%%%%%%%
\subsection{Detecting flavor}
\label{sec:detection_flavor}

Neutrino telescopes detect high-energy neutrinos through the light made in their interactions.
A neutrino that interacts with a nucleon in, or near, a large volume of ice or water does so via a charged-current (CC) interaction, which makes the charged lepton of its flavor and a shower of hadrons, or via a neutral-current (NC) interaction, which makes only the hadrons~\cite{Cooper-Sarkar:2011jtt}.
The charged particles emit Cherenkov light, which optical modules along vertical cables record.
From the amount, timing, and pattern of this light, the telescope infers the energy and direction of the event and sorts it into one of three types, each made by a different mix of flavors and interactions: tracks, showers, and double cascades.

Tracks are made by the muons from $\nu_\mu$ CC interactions and, less often, from the decays of the taus made in $\nu_\tau$ CC interactions, 17\% of which yield a muon~\cite{ParticleDataGroup:2024cfk}.
Because a muon travels for kilometers, a track can start far outside the telescope, which gives tracks the largest effective area of the three types (the area that, multiplied by the neutrino flux, gives the rate of detected events).
Its length fixes its direction to about a degree or better.
The muon loses energy on its way, however, so the energy that it deposits in the telescope bounds that of the neutrino only from below.

Showers are made by $\nu_e$ and $\nu_\tau$ CC interactions and by NC interactions of every flavor, as well as by $\nu_\mu$ CC interactions whose muon goes unnoticed (misidentified tracks).
A shower is much shorter than a track, so it must start inside the telescope to be detected.
Its shortness also means that its direction must be inferred from the angular distribution of its Cherenkov light, which scattering blurs much more in ice than in water~\cite{Sudoh:2023qrz}.
In our detector responses, the median angle between a neutrino and its shower, at a measured energy of 100~TeV, is 8--15$^\circ$ in ice and 2--4$^\circ$ in water (\figu{pointing}).
Because it starts inside the telescope, a shower deposits there nearly all of its energy, which most telescopes measure to about 10\%~\cite{IceCube:2013dkx}.
For a given neutrino energy, the deposited energy depends on the channel, \ie, on the flavor and the interaction: a $\nu_e$ CC interaction deposits nearly the whole neutrino energy; a $\nu_\tau$ CC interaction, all but the energy of the neutrinos from the tau decay; and an NC interaction, only the energy of the hadrons.

Double cascades are made by $\nu_\tau$ CC interactions in which the tau decays into hadrons or an electron, as 83\% of taus do, so that the interaction and the decay each make a shower inside the telescope.
The tau travels about 50~m per PeV of its energy before decaying, so the two showers can be seen apart only at high energies~\cite{Learned:1994wg}.
IceCube has identified several astrophysical $\nu_\tau$ candidates~\cite{IceCube:2020fpi, IceCube:2024nhk}.
Its effective areas for events that begin inside the detector~\cite{IceCube:2025ole, IceCube:MESEflavorData} imply that double cascades make up about 4\% of its $\nu_\tau$ CC events at a neutrino energy of 100~TeV and 30\% at 1~PeV.
In our responses, double cascades have the same energy and angular resolutions as showers.
They tag $\nu_\tau$, although events of other channels are sometimes mistaken for them.

Because we leave the normalization and spectral index of each source free (Sec.~\ref{sec:statistics}), its flavor composition is measured by the relative numbers and energies of the events of each type~\cite{Beacom:2003nh}.
The ratio of tracks to showers fixes the $\nu_\mu$ fraction.
Showers measure the sum of the $\nu_e$ and $\nu_\tau$ fractions.
The distribution of their energies separates the two only weakly, since both flavors deposit similar energies.
Double cascades break this near-degeneracy.

%%%%%%%%%%%%%%%%%%%%%%%%%%%%%%%%%%%%%%%%%%%%%%%%%%%%%%%%
\subsection{IceCube's public data}
\label{sec:detection_data}

We build every telescope from two data sets that IceCube~\cite{IceCube:2016zyt} has made public: IceTracks-DR2, for tracks, and the medium-energy starting events (MESE), for showers and double cascades.
Their detector responses are computed by IceCube from its simulations, after event selection and reconstruction, and include the effect of crossing Earth.
Since IceCube computed this effect with its own neutrino cross sections, we keep them fixed.
A third data set, the simulation of IceCube's high-energy starting events (HESE)~\cite{IceCube:2020wum, IceCube:HESEdata}, above 60~TeV, serves only as a cross-check (Appendix~\ref{app:icecube}).

IceTracks-DR2 (DR2 hereafter)~\cite{IceCube:2026ifi, IceCube:DR2Data} is IceCube's sample of tracks for source searches, collected from 2008 to 2022.
In bins of neutrino energy and declination, it gives the effective area and the distribution of measured energies and of angles between the track and the neutrino.
Our forecasts use its tables for the complete detector, which has run since 2011.

MESE~\cite{IceCube:2025ewu, IceCube:2025ole, IceCube:MESEflavorData} holds the events that begin inside IceCube, with deposited energies from about 1~TeV, collected over 11.4~years.
Requiring that their first light appear well inside the detector rejects the atmospheric muons that enter from outside.
Its release gives the effective areas of showers, tracks, and double cascades for each flavor, interaction, and direction, and the distribution of their measured energies.
We leave out its tracks, since many of them are also among IceCube's through-going tracks (Appendix~\ref{app:icecube}).
Because the energy distributions mix all flavors, we split them by channel with a model of each channel's deposited energy (Appendix~\ref{app:responses}).
We take the angular resolution of showers, which the release does not give, and the precision of their deposited energy from IceCube's deep-learning cascade selection~\cite{Abbasi:2021ryj, IceCube:2023ame, IceCube:GalacticPlaneData}.

%%%%%%%%%%%%%%%%%%%%%%%%%%%%%%%%%%%%%%%%%%%%%%%%%%%%%%%%
\subsection{Eight telescopes}
\label{sec:detection_telescopes}

Table~\ref{tab:telescopes} lists the eight telescopes that we consider: IceCube, KM3NeT/ARCA (ARCA for short), and Baikal-GVD (GVD), which take data today (the existing telescopes), and P-ONE, TRIDENT, NEON, HUNT, and IceCube-Gen2, which are being built or planned.
We move IceCube's responses to the site of each telescope, following the path of the source across its local sky hour by hour, and scale them to its size: shower rates with its instrumented volume and track rates with its effective area.
Wherever a collaboration has published part of the response (an effective area, an energy or angular resolution, an event selection, a background), that part replaces IceCube's.
The water telescopes P-ONE, NEON, and HUNT, which publish no shower selection, take the missing parts of their shower responses from ARCA.
We check every telescope against its collaboration's published performance, such as event rates and discovery potentials (Appendix~\ref{app:telescopes}).
We assume ten years of data from each.

IceCube-Gen2 contains IceCube, so the combination of all eight telescopes includes IceCube twice: ten years on its own and ten more within IceCube-Gen2, as would happen if IceCube-Gen2 were completed after IceCube's ten years.
This matters little, since adding IceCube-Gen2 to the other seven telescopes narrows the 68\% interval of the $\nu_\mu$ fraction at Earth by at most 5\% for NGC~1068 and for TXS~0506+056, steady or flaring.

%%%%%%%%%%%%%%%%%%%%%%%%%%%%%%%%%%%%%%%%%%%%%%%%%%%%%%%%
\begin{table*}[t]
  \caption{\label{tab:telescopes}\textbf{\textit{The eight neutrino telescopes.}}
  Site, medium, depth of the center of the instrumented volume, and size, the volume with which our shower rates scale.
  For each event type, ``Own'' means that we use the response that the collaboration has published, and ``IceCube'' or ``ARCA'' that we take it from that telescope; ``Own + IceCube'' or ``Own + ARCA'' combines the two.
  Appendix~\ref{app:telescopes} gives the details.}
  \centering
  \begin{ruledtabular}
  \begin{tabular}{lllllll}
    Telescope & Site & Medium, depth & Size & Tracks & Showers & Double cascades \\
    \hline
    IceCube      & South Pole              & Ice, 1.95~km               & 1~km$^3$                       & Own           & Own           & Own \\
    KM3NeT/ARCA  & $36^\circ16'$\,N        & Sea, 3.11~km               & 1~km$^3$                       & Own           & Own           & IceCube \\
    Baikal-GVD   & $51^\circ46'$\,N        & Lake, 1.01~km              & 20 clusters\footnote{Our choice: about 1~km$^3$, the full size that \Ref~\cite{Saurenhaus:2026hzj} assumes for Baikal-GVD.} & Own + IceCube & Own           & IceCube \\
    P-ONE        & $47^\circ46'$\,N        & Sea, 2.16~km               & 0.37~km$^3$\footnote{Our choice, from the layout of its strings~\cite{Twagirayezu:2023cpv} (Appendix~\ref{app:pone}).} & Own + IceCube & ARCA          & IceCube \\
    TRIDENT      & $17.4^\circ$\,N         & Sea, 3.1~km                & 7.5~km$^3$                     & Own           & Own           & Own \\
    NEON\footnote{Our choice of site and depth: TRIDENT's site, in the South China Sea, where NEON is proposed~\cite{Zhang:2024slv}, at the deeper of the two depths that NEON studies.} & $17.4^\circ$\,N & Sea, 3.5~km & 6.8~km$^3$                     & Own + IceCube & Own + ARCA    & IceCube \\
    HUNT\footnote{Our choice of site and depth: its candidate site in the South China Sea~\cite{Huang:2023mzt}, with its 2025 clusters on the seabed, 3~km deep~\cite{Huang:2025auf}.} & $17.4^\circ$\,N & Sea, 2.06~km & 34~km$^3$                      & Own + IceCube & ARCA          & IceCube \\
    IceCube-Gen2 & South Pole              & Ice, 2.02~km               & IceCube + 4.9~km$^3$\footnote{Our choice: the volume for starting events in the code behind IceCube-Gen2's design report, 5.9~km$^3$~\cite{IceCube-Gen2:TDR, toise}, minus IceCube's. Two definitions of IceCube's volume leave 4.9 or 5.3~km$^3$; we take the smaller.} & Own + IceCube & Own + IceCube & Own \\
  \end{tabular}
  \end{ruledtabular}
\end{table*}
%%%%%%%%%%%%%%%%%%%%%%%%%%%%%%%%%%%%%%%%%%%%%%%%%%%%%%%%

%%%%%%%%%%%%%%%%%%%%%%%%%%%%%%%%%%%%%%%%%%%%%%%%%%%%%%%%
\subsection{Expected events}
\label{sec:detection_events}

We keep tracks only from local zenith angles above $85^\circ$, \ie, from below or near the horizon, where Earth stops the atmospheric muons that would otherwise far outnumber them.
Showers and double cascades come from all directions at IceCube and ARCA, whose selections reject these muons, and from the same directions as tracks at the other sites.
GVD alone keeps the stricter cuts of its own analyses on the measured direction: tracks from at least $10^\circ$ below the horizon, showers below 70~TeV and double cascades from about $15^\circ$ below it, and showers above 70~TeV from all directions (Appendix~\ref{app:gvd}).
For one telescope and one event type, which we call a sample, $k$, the expected number of events in bin $i$ of measured energy and of angular distance from the source is
\begin{equation}
  \label{equ:events}
  \mu_{ki} = \sum_{\alpha} \int dE\, \frac{d\Phi_\alpha}{dE}\, \mathcal{R}_{k\alpha i}(E,\boldsymbol{\eta}) + b_{ki}(\boldsymbol{\eta}) ,
\end{equation}
where $d\Phi_\alpha/dE$ is the flux of $\nu_\alpha$ and $\bar\nu_\alpha$ from the source at Earth (Sec.~\ref{sec:sources}), $\mathcal{R}_{k\alpha i}$ is the response of the sample, which folds in the exposure, the energy and angular resolutions, and the path of the source across the sky, and $b_{ki}$ is the background.
The bins of measured energy are 0.2 wide in $\log_{10}E$ (0.35 for KM3NeT/ARCA, as in its release) and cover the energies at which the source yields events, with 11 to 34 bins per sample.
Within each, five rings of angular distance from the source, with edges at 0.5, 1, 1.5, 2, and 3 times the median angle of the source's events at that energy (at most $60^\circ$), separate the source from the background.
Both the response and the background depend on the nuisance parameters $\boldsymbol{\eta}$, which describe the systematic uncertainties (Sec.~\ref{sec:detection_bkg}).

%%%%%%%%%%%%%%%%%%%%%%%%%%%%%%%%%%%%%%%%%%%%%%%%%%%%%%%%
\subsection{Backgrounds and systematic uncertainties}
\label{sec:detection_bkg}

Three backgrounds share the region around a source: atmospheric neutrinos, atmospheric muons, and the diffuse flux of astrophysical neutrinos from all other sources.
Where a published background exists, as for MESE, ARCA, and GVD, we use it.
Our calculation only completes it and gives its uncertainties.

Atmospheric neutrinos, made when cosmic rays hit the atmosphere, dominate the background at TeV energies.
We compute their conventional flux, from the decays of pions and kaons, and their prompt flux, from the decays of charmed mesons, with MCEq~\cite{Fedynitch:2015zma}, using the H4a cosmic-ray model~\cite{Gaisser:2011klf} and the SIBYLL-2.3d hadronic-interaction model~\cite{Riehn:2019jet}.
Those from above often arrive together with muons of their own air shower, so that IceCube's starting-event selection rejects them.
We compute this self-veto~\cite{Schonert:2008is, Gaisser:2014bja} as IceCube does~\cite{Arguelles:2018awr}.

Atmospheric muons that survive the selections matter mainly for showers, since our tracks come only from directions in which Earth absorbs the muons (Sec.~\ref{sec:detection_events}).
They come from IceCube's and ARCA's published samples, scaled to the size and depth of each telescope~\cite{Bugaev:1998bi}.

The diffuse flux follows IceCube's 2026 combined fit~\cite{IceCube:2025ewu}.
Its flavor composition is unknown, so we fit it together with that of the source (Sec.~\ref{sec:statistics}).

The systematic uncertainties enter as nuisance parameters, 55 for the eight telescopes, with priors from published estimates where they exist and otherwise from our own checks or assumptions (Appendix~\ref{app:systematics}).
They cover the atmospheric neutrino fluxes (their normalization, the cosmic-ray spectrum and composition, and pion and kaon production in air showers~\cite{Barr:2006it}), the diffuse flux (its normalization, spectral shape, and flavor composition), the efficiency, energy scale, and pointing of each telescope, the deposited energy of each channel, the misidentification of event types, and the atmospheric muons.

Each parameter changes the expected events linearly, through a template computed in advance.
An efficiency scales the signal and the neutrino backgrounds of its telescope; an energy scale shifts the measured energies; a pointing parameter stretches the angular distances of the signal.
The deposited-energy parameters shift the energies measured for each channel; the misidentification parameter scales the events assigned to the wrong type.

The atmospheric and diffuse fluxes, the deposited energies, and the misidentification have one set of parameters for all telescopes.
Efficiency, energy scale, pointing, and atmospheric muons have their own parameters for each telescope.
The exceptions are three parts of IceCube's public data that several telescopes use: the effective area and the energy scale of DR2's tracks and the pointing of IceCube's showers.
Since an error in one of these parts would affect every telescope that uses it alike, each part has one parameter for all those telescopes.

%%%%%%%%%%%%%%%%%%%%%%%%%%%%%%%%%%%%%%%%%%%%%%%%%%%%%%%%
%%%%%%%%%%%%%%%%%%%%%%%%%%%%%%%%%%%%%%%%%%%%%%%%%%%%%%%%
\section{Sources}
\label{sec:sources}

\begin{figure}[t]
  \centering
  \includegraphics[width=\columnwidth]{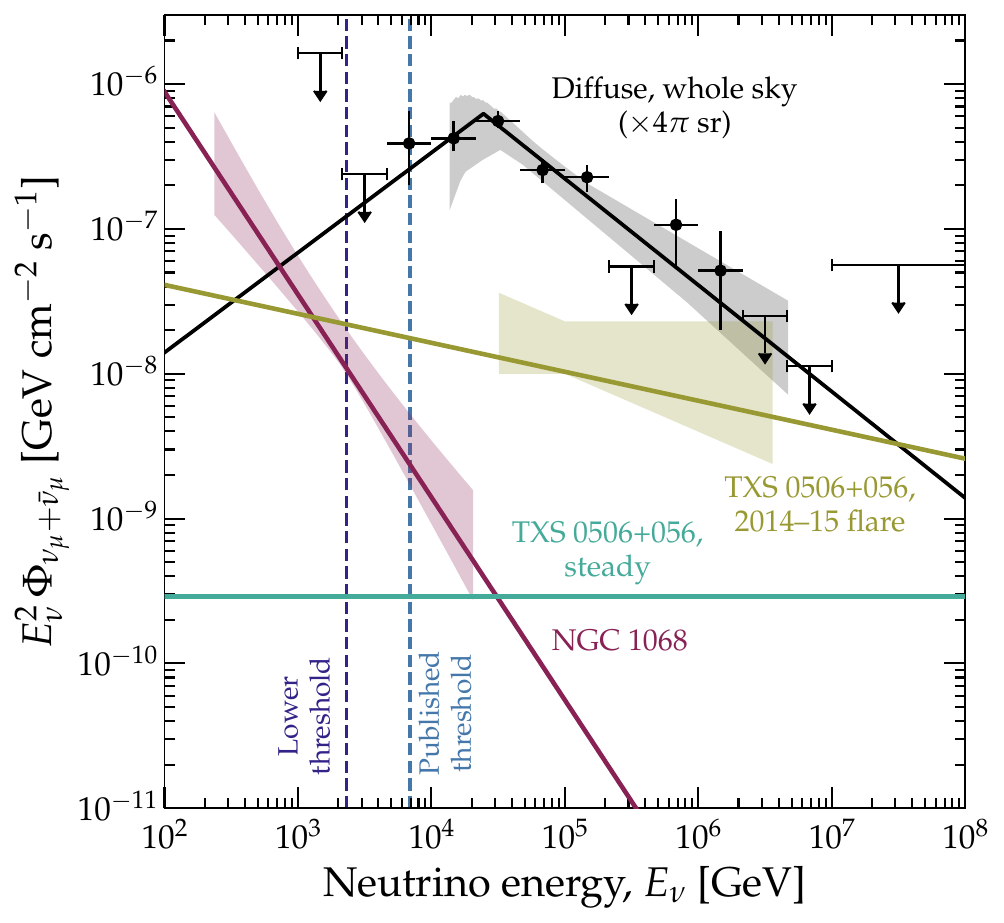}
  \caption{\label{fig:spectra}\textbf{\textit{Neutrino spectra of the sources.}}
  Fluxes of $\nu_\mu + \bar\nu_\mu$ at Earth used in this work (lines), after the scaling to IceCube's fitted events (Sec.~\ref{sec:sources}), and IceCube's fits to NGC~1068~\cite{IceCube:2025gdd} and to the 2014--15 flare of TXS~0506+056~\cite{IceCube:2018cha} (shading, 68\%~C.L.).
  The diffuse flux, times $4\pi$~sr, is IceCube's combined fit~\cite{IceCube:2025ewu} (line, with its 68\%~C.L.\ band) and its measurement in energy bands (points; upper limits where the 68\% range reaches zero).
  The vertical lines mark the energy at which KM3NeT/ARCA's published shower selection becomes half efficient for horizontal showers and the lower threshold of \figu{money_plot} (Sec.~\ref{sec:results_threshold}).
  Most of NGC~1068's neutrinos lie below these thresholds; the flare reaches far above them.}
\end{figure}

Figure~\ref{fig:spectra} shows the neutrino fluxes of the sources that we study, NGC~1068 and TXS~0506+056, next to the diffuse flux and the shower thresholds of the water telescopes.
We describe the flux of each source at Earth as
\begin{equation}
  \label{equ:spectrum}
  \frac{d\Phi_{\alpha}}{dE} = \fE{\alpha}\, \Phi_0 \left(\frac{E}{E_0}\right)^{-\gamma} ,
\end{equation}
where $\Phi_0$ is the flux of all flavors of neutrinos and antineutrinos at a reference energy $E_0$, and $\gamma$ is the spectral index.
Both are free in the fits unless stated otherwise.
IceCube has measured these sources with tracks, so its observations fix their $\nu_\mu + \bar\nu_\mu$ flux, $\fE{\mu} \Phi_0$.
Whatever true flavor composition we assume, we keep this flux at its measured value, which sets the true $\Phi_0$.
The published fluxes, however, come from IceCube analyses whose samples and responses differ from the public ones that we use, so our IceCube response would detect from each source a number of events different from the one that IceCube attributes to it.
To remove this difference, we scale each published flux so that the two numbers match.

\subsection{NGC~1068}

We take IceCube's 2026 fit~\cite{IceCube:2025gdd}, a $\nu_\mu + \bar\nu_\mu$ flux of $4.7\times10^{-14}$~GeV$^{-1}$~cm$^{-2}$~s$^{-1}$ at 1~TeV with $\gamma = 3.4$.
We scale it by 0.75, so that our IceCube response yields the 102.2 events that IceCube found in 13.1~years of tracks, instead of 136.
This spectrum falls so steeply that, of its neutrinos above 1~TeV, fewer than 1\% have energies above 6.9~TeV, the energy at which the published shower selection of ARCA, which P-ONE and NEON share, becomes half efficient for horizontal showers.
As a result, most of its showers are too faint to be selected.

We also test the three other spectral shapes for NGC~1068 that \Ref~\cite{Schumacher:2025qca} used, each with the normalization of its paper instead of our scaling.
The first is a power law with an exponential cutoff, $E^{-2} e^{-E/E_{\rm cut}}$ with $E_{\rm cut} = 2.5$~TeV, normalized there so that IceCube would detect from it as many events as from its 2022 power-law fit~\cite{IceCube:2022der}.
The second is the disk-corona model of \Ref~\cite{Kheirandish:2021wkm}, in which protons accelerated stochastically in the magnetized corona above the accretion disk make the neutrinos, as in earlier coronal models~\cite{Murase:2019vdl, Inoue:2019yfs}.
We take its case with high cosmic-ray pressure, as \Ref~\cite{Schumacher:2025qca} did.
The third is the torus-wind model of \Ref~\cite{Inoue:2022yak}, in which protons accelerated at shocks in a wind from the accretion disk make the neutrinos.
We raise its prediction by the factor by which its authors draw IceCube's best fit below the published one (Appendix~\ref{app:further}).
In the fits, each keeps its own shape, with its normalization free and, for the cutoff, its index and cutoff energy too.

\subsection{TXS~0506+056}

We study this source in two forms.
As in \Ref~\cite{Schumacher:2025qca}, a steady-state analog (the steady TXS~0506+056, for short) emits at all times the flux that IceCube fitted to its time-integrated signal from 2011 to 2020~\cite{IceCube:2022der}: $2.7\times10^{-16}$~GeV$^{-1}$~cm$^{-2}$~s$^{-1}$ at 1~TeV with $\gamma = 2.0$.
Its spectrum is harder than that of NGC~1068, so the two steady sources show how the measurement depends on the spectral index.
That flux is an average over years that include the 2014--15 flare, not the emission of TXS~0506+056 outside the flare.
We scale it by 1.08, so that our IceCube response yields the 9.0 events found in DR2~\cite{IceCube:2026ifi}, instead of 8.4.

The 2014--15 flare is the excess of neutrinos that IceCube found over 158~days, fitted with a constant flux over that time~\cite{IceCube:2018cha}: a $\nu_\mu + \bar\nu_\mu$ fluence, $F = E^2\,dN/dE$, of $2.2\times10^{-4}$~TeV~cm$^{-2}$ at 100~TeV with $\gamma = 2.2$.
We scale it by 0.64, so that our IceCube response yields the 13 events that IceCube found, instead of 20.
To see how the measurement depends on the brightness and duration of a flare, we also consider flares with ten times this fluence, flares that deliver either fluence within 10 or 1~days, and flares whose spectrum is suppressed below 30~TeV by a factor $e^{-30~{\rm TeV}/E}$, with as many IceCube tracks as the unsuppressed ones.
The harder spectrum of the flare puts 10\% of its neutrinos above 1~TeV beyond ARCA's shower threshold.
Together with its short duration, which keeps the background low, this makes a flare easier to measure than the steady sources (Sec.~\ref{sec:results}).

\subsection{Source stacks}

Sources that make neutrinos in the same way share one flavor composition, so measuring several of them together adds up their events.
We consider three stacks.
The first holds four Seyfert galaxies from IceCube's 2026 analysis~\cite{IceCube:2025gdd}, NGC~1068, NGC~4151, CGCG~420-015, and NGC~3079, each with the spectral index and the number of events that the analysis fitted to it.
The second holds $N = 5$ to 30 sources like NGC~1068, spread evenly over five bands of declination of equal solid angle.
The third is ten years of flares like that of TXS~0506+056, whose number above a fluence $F$ falls as $F^{-3/2}$, as for sources spread uniformly in space, with one of them at least as bright as that of TXS~0506+056.

%%%%%%%%%%%%%%%%%%%%%%%%%%%%%%%%%%%%%%%%%%%%%%%%%%%%%%%%
%%%%%%%%%%%%%%%%%%%%%%%%%%%%%%%%%%%%%%%%%%%%%%%%%%%%%%%%

%%%%%%%%%%%%%%%%%%%%%%%%%%%%%%%%%%%%%%%%%%%%%%%%%%%%%%%%
%%%%%%%%%%%%%%%%%%%%%%%%%%%%%%%%%%%%%%%%%%%%%%%%%%%%%%%%
\section{Statistical methods}
\label{sec:statistics}

%%%%%%%%%%%%%%%%%%%%%%%%%%%%%%%%%%%%%%%%%%%%%%%%%%%%%%%%
\subsection{Measuring the composition at Earth}
\label{sec:statistics_earth}

We forecast the median outcome of each measurement in a frequentist framework, with Asimov data~\cite{Cowan:2010js}: in every bin, the observed number of events, $n_{ki}$, equals the number expected, $\mu_{ki}$ [\equ{events}], for the true flavor composition and with every nuisance parameter at its nominal value.
Unless stated otherwise, the true composition is pion decay.
For a test composition at Earth, $\boldsymbol{f}_\oplus$, we compare the expected and observed events through the Poisson log-likelihood ratio, to which each nuisance parameter with a Gaussian prior adds a penalty,
\begin{equation}
  \label{equ:chi2}
  \chi^2 = \sum_{k,i} 2\left[\mu_{ki}-n_{ki}+n_{ki}\ln\frac{n_{ki}}{\mu_{ki}}\right] + \sum_j \left(\frac{\eta_j}{\sigma_j}\right)^2 ,
\end{equation}
where $\eta_j$ is the shift of the $j$-th nuisance parameter from its nominal value and $\sigma_j$ is the width of its prior.
Parameters without a Gaussian prior, such as the normalization of the prompt atmospheric flux, are only kept within bounds.
We minimize $\chi^2$ over the normalization and spectral index of the source and over all nuisance parameters, \ie, we profile them, and subtract its value at the true parameters, $\chi^2_{\rm truth}$, zero for Asimov data,
\begin{equation}
  \label{equ:dchi2}
  \Delta\chi^2(\boldsymbol{f}_\oplus) = \min_{\Phi_0,\gamma,\boldsymbol{\eta}} \chi^2 - \chi^2_{\rm truth} .
\end{equation}

We draw regions in the flavor triangle where $\Delta\chi^2$ is below 2.30 (68\%~C.L.) and 6.18 (95\%~C.L.), the levels for two free parameters, $\fE{e}$ and $\fE{\mu}$, by Wilks' theorem~\cite{Wilks:1938dza}.
Near the edges of the triangle, where a flavor fraction vanishes, these levels are only approximate.
A benchmark composition is ruled out at a given C.L.\ when its $\Delta\chi^2$ exceeds the corresponding level.
For a single fraction, $\fE{\alpha}$, the 68\% and 95\%~C.L.\ intervals are the values at which $\Delta\chi^2$, minimized over the other fractions, is below 1 and 3.84.
Our main results include all the systematic uncertainties of Sec.~\ref{sec:detection_bkg}, among them the flavor composition of the diffuse flux, which we fit assuming no $\nu_\tau$ at its sources.
For comparison, we also show results with statistical uncertainties only, in which the sole nuisance parameter of each sample is the normalization of its background, with a 10\% prior.

A telescope's systematic uncertainties are the same for every source that it sees, so we fit the sources of a stack jointly, with one flavor composition and one set of nuisance parameters for all of them,
\begin{equation}
  \label{equ:stack}
  \chi^2_{\rm stack} = \sum_{s} \chi^2_{{\rm data},s}\!\left(\boldsymbol{f}_\oplus,\Phi_{0,s},\gamma_s,\boldsymbol{\eta}\right) + \sum_j \left(\frac{\eta_j}{\sigma_j}\right)^2 ,
\end{equation}
where $\chi^2_{{\rm data},s}$ is the first sum of \equ{chi2} for source $s$, which keeps its own normalization, $\Phi_{0,s}$, and spectral index, $\gamma_s$.
Adding up separate fits instead would count each systematic uncertainty once per source and overstate the result.
The population of flares enters as one source per bin of fluence.
Appendix~\ref{app:statistics} gives the details of the scans and of the joint fits.

%%%%%%%%%%%%%%%%%%%%%%%%%%%%%%%%%%%%%%%%%%%%%%%%%%%%%%%%
\subsection{Inferring the $\nu_e$ fraction at the source}
\label{sec:statistics_fes}

We infer the flavor composition at the source from the one measured at Earth through \equ{earth}, keeping the mixing parameters at their best fit (Sec.~\ref{sec:flavor}).
We restrict this inference to sources that make no $\nu_\tau$, like all three benchmarks, so that a single parameter, the $\nu_e$ fraction at the source, $\fS{e}$, sets their composition.
At each value of $\fS{e}$, we take the composition at Earth from \equ{line}, $\boldsymbol{f}_\oplus(\fS{e})$, and minimize $\chi^2$ there, as in \equ{dchi2},
\begin{equation}
  \label{equ:dchi2fes}
  \Delta\chi^2(\fS{e}) = \min_{\Phi_0,\gamma,\boldsymbol{\eta}} \chi^2\!\left[\boldsymbol{f}_\oplus(\fS{e})\right] - \chi^2_{\rm truth} .
\end{equation}
The intervals of $\fS{e}$ at 68\% and 95\%~C.L.\ are where $\Delta\chi^2(\fS{e})$ lies below 1 and 3.84.
This procedure, also followed in \Ref~\cite{Bustamante:2026knw}, is a frequentist version of the Bayesian inference introduced in \Ref~\cite{Bustamante:2019sdb} and used in \Refs~\cite{Song:2020nfh, Liu:2023flr, IceCube:2025ole} for the diffuse flux.

%%%%%%%%%%%%%%%%%%%%%%%%%%%%%%%%%%%%%%%%%%%%%%%%%%%%%%%%
\subsection{Inferring the magnetic field}
\label{sec:statistics_bfield}

If the muons cool in a source that makes pions, its composition changes at a critical energy, $E_c$, set by the magnetic field [\equ{ecrit}].
Unlike in Sec.~\ref{sec:statistics_fes}, $\fS{e}$ here is not a free parameter.
We fix the composition below $E_c$ at pion decay, $\fS{e} = 1/3$, which becomes muon-damped, $\fS{e} = 0$, above $E_c$.
In place of \equ{spectrum}, the flux of each flavor at Earth becomes
\begin{equation}
  \label{equ:bent}
  \frac{d\Phi_\alpha}{dE} = \Phi_0 \left(\frac{E}{E_0}\right)^{-\gamma} e^{-\beta\ln^2(E/E_0)}\, \mathcal{F}_\alpha(E;E_c) ,
\end{equation}
where $\mathcal{F}_\alpha$ is the flux of $\nu_\alpha$ relative to the flux of all flavors without cooling (Appendix~\ref{app:cooling}).
Unless stated otherwise, the curvature, $\beta$, is free within $\pm1$, so that the source's intrinsic spectrum, \ie, its spectrum without cooling, may bend.
If that spectrum is known, $\beta = 0$.
At each $E_c$ on a grid, we compute the events [\equ{events}] from this flux and minimize $\chi^2$ [\equ{chi2}] over the other parameters,
\begin{equation}
  \label{equ:dchi2ec}
  \Delta\chi^2(E_c) = \min_{\Phi_0,\gamma,\beta,\boldsymbol{\eta}} \chi^2(E_c) - \chi^2_{\rm truth} .
\end{equation}
Converted with \equ{ecrit}, the 68\% and 95\%~C.L.\ intervals of $E_c$, where $\Delta\chi^2(E_c)$ lies below 1 and 3.84, become those of the measured magnetic field, $\hat{B}$.
We also fit a source without cooling, $E_c \to \infty$, with pion decay at all energies.
Its $\Delta\chi^2$ measures how strongly the data favor cooling.
Earlier versions of this method limited the field in the sources of the diffuse flux with IceCube data and Bayesian statistics~\cite{Bustamante:2020bxp} and tested for cooling in the sources of its extragalactic part~\cite{Bustamante:2026knw}.

%%%%%%%%%%%%%%%%%%%%%%%%%%%%%%%%%%%%%%%%%%%%%%%%%%%%%%%%
%%%%%%%%%%%%%%%%%%%%%%%%%%%%%%%%%%%%%%%%%%%%%%%%%%%%%%%%
\section{Results}
\label{sec:results}

%%%%%%%%%%%%%%%%%%%%%%%%%%%%%%%%%%%%%%%%%%%%%%%%%%%%%%%%
\begin{table*}[t!]
  \caption{\label{tab:headline}\textbf{\textit{How well the flavor composition of each source can be measured.}}
  For each set of telescopes, the two columns give the 68\%~C.L.\ intervals of the $\nu_\mu$ fraction at Earth, $\fE{\mu}$, and of the inferred $\nu_e$ fraction at the source, $\fS{e}$, assuming that the source makes no $\nu_\tau$.
  The true values are 0.34 and 1/3, those of pion decay.
  All systematic uncertainties are included.
  Each telescope observes a steady source and the population of flares for 10 years, and the 2014--15 flare of TXS~0506+056 during its 158 days.
  The last two columns move the shower thresholds of the water telescopes down to a third of the published ones, except HUNT's, kept at 10~TeV (Sec.~\ref{sec:results_threshold}).
  Dashes mark combinations that we did not compute.}
  \centering
  \begin{ruledtabular}
  \begin{tabular}{L{4.55cm}cccccccc}
    & \multicolumn{2}{c}{IceCube} & \multicolumn{2}{c}{\begin{tabular}{@{}c@{}}IceCube + KM3NeT/ARCA\\+ Baikal-GVD\end{tabular}} & \multicolumn{2}{c}{All eight} &
    \multicolumn{2}{c}{\begin{tabular}{@{}c@{}}All eight, lower\\shower thresholds\end{tabular}} \\
    \cline{2-3} \cline{4-5} \cline{6-7} \cline{8-9}
    Source & $\fE{\mu}$ & $\fS{e}$ & $\fE{\mu}$ & $\fS{e}$ & $\fE{\mu}$ & $\fS{e}$ & $\fE{\mu}$ & $\fS{e}$ \\
    \hline
    % Generated by code/paper_numbers.py from data/plan_a/flavor_uncertainty.json; do not edit by hand.
NGC 1068 & 0--1 & 0--1 & 0.04--1 & 0--1 & 0.16--0.64 & 0--0.79 & 0.21--0.54 & 0--0.60\footnotemark[1] \\
TXS 0506+056, steady & 0--1 & 0--1 & 0.04--1 & 0--1 & 0.21--0.51 & 0--0.77 & 0.21--0.51 & 0--0.77 \\
TXS~0506+056, flare & 0.03--1 & 0--1 & 0.12--0.73 & 0--1 & 0.25--0.43 & 0.06--0.57\footnotemark[1] & 0.26--0.43 & 0.08--0.56\footnotemark[1] \\
The flare, $10\times$ brighter & 0.17--0.58 & 0--0.87 & 0.25--0.45 & 0.04--0.59\footnotemark[1] & 0.32--0.37 & 0.25--0.41\footnotemark[1]\textsuperscript{,}\footnotemark[2] & \multicolumn{2}{c}{---} \\
Four Seyferts stacked & 0.02--1 & 0--1 & 0.09--1 & 0--1 & 0.21--0.48 & 0.02--0.58\footnotemark[1] & \multicolumn{2}{c}{---} \\
A population of flares & 0.12--0.81 & 0--1 & 0.23--0.48 & 0--0.66 & 0.31--0.37 & 0.24--0.42\footnotemark[1]\textsuperscript{,}\footnotemark[2] & \multicolumn{2}{c}{---} \\
Flare pop.\ suppressed $<30$~TeV & 0.16--0.62 & 0--0.90 & 0.27--0.43 & 0.07--0.57\footnotemark[1] & 0.33--0.36 & 0.27--0.40\footnotemark[1]\textsuperscript{,}\footnotemark[2] & \multicolumn{2}{c}{---}

  \end{tabular}
  \footnotetext[1]{Neutron decay ruled out at 95\%~C.L.}
  \footnotetext[2]{Muon damping ruled out at 95\%~C.L.}
  \end{ruledtabular}
\end{table*}
%%%%%%%%%%%%%%%%%%%%%%%%%%%%%%%%%%%%%%%%%%%%%%%%%%%%%%%%

%%%%%%%%%%%%%%%%%%%%%%%%%%%%%%%%%%%%%%%%%%%%%%%%%%%%%%%%
\subsection{Steady sources}
\label{sec:results_steady}

\begin{figure*}[t]
  \centering
  \includegraphics[width=\textwidth]{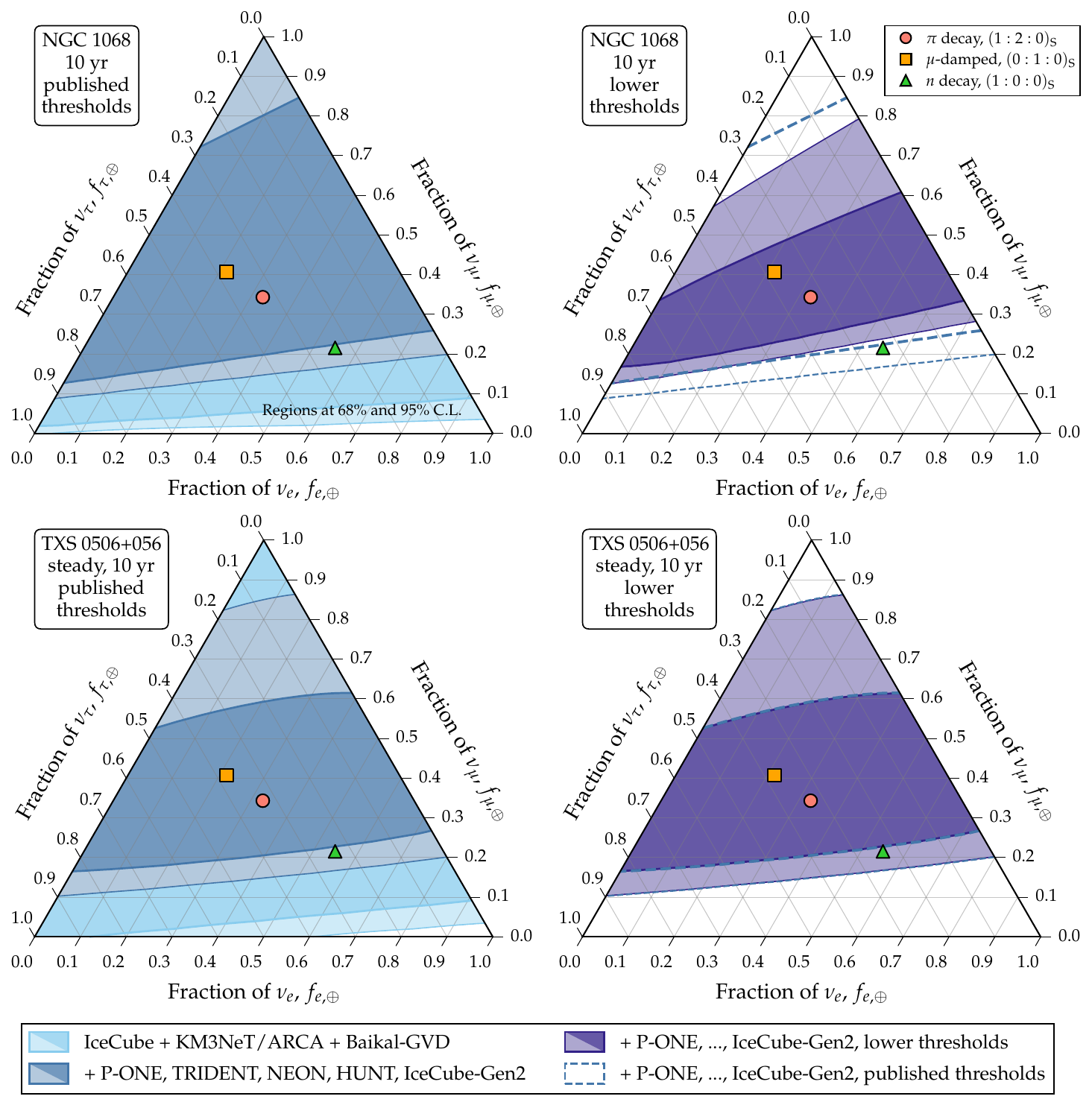}
  \caption{\label{fig:steady}\textbf{\textit{Flavor composition of steady sources that combined telescopes could measure.}}
  For a true pion-decay composition, every systematic uncertainty, and 10 years of data from each telescope.
  The lower thresholds move the shower thresholds of the water telescopes down to a third of the published ones, except HUNT's, kept at 10~TeV.
  They shrink the regions of NGC~1068, with its steep spectrum, but hardly those of TXS~0506+056, with its harder one.
  See Secs.~\ref{sec:sources} and~\ref{sec:results_threshold} for details.}
\end{figure*}

Table~\ref{tab:headline} lists, for every source and set of telescopes, how precisely the $\nu_\mu$ fraction at Earth and the inferred $\nu_e$ fraction at the source are measured and which benchmarks are ruled out.
Figure~\ref{fig:steady} shows the allowed regions for the two steady sources: NGC~1068 and the steady analog of TXS~0506+056.

\textbf{With the published shower selections, IceCube alone and the three existing telescopes leave the flavor composition of either source almost unconstrained.}
\textbf{All eight telescopes together rule out neutron decay at 68\%~C.L., but not at 95\%, for NGC~1068 and the steady TXS~0506+056 alike, and cannot tell muon damping apart from pion decay.}
The two differ by 0.06 in the $\nu_\mu$ fraction at Earth, so telling them apart takes measuring that fraction to about $\pm0.03$ at 68\%~C.L., 5--8 times more precisely than these measurements do.
Allowed regions are bands of nearly constant $\fE{\mu}$, because tracks fix it while showers separate $\nu_e$ from $\nu_\tau$ only weakly (Sec.~\ref{sec:detection_flavor}).

The measurement is weak because the flavor information comes from showers, which are few and outnumbered at every energy, by the atmospheric neutrinos below about 30~TeV and by the diffuse astrophysical flux above (\figu{energy_ngc1068}).
In ten years, the eight telescopes collect about 750 tracks from NGC~1068 but fewer than 40 showers, most of them in HUNT, TRIDENT, and NEON.
Within the region around NGC~1068 that holds about half of its showers, IceCube, whose ice blurs shower directions, sees one of them against more than a hundred background showers, whereas HUNT, in water and with a far larger volume, sees 8 against about 23.
As a result, HUNT dominates the measurement (Sec.~\ref{sec:results_threshold}).
Its unpublished shower pointing is the largest uncertainty of our forecast (Sec.~\ref{sec:results_robustness}).

Lower shower detection thresholds help NGC~1068 the most (\figu{steady}, right).
Moving the thresholds of the water telescopes down to a third of the published ones, 2.3~TeV for those that share ARCA's selection (HUNT's stays at 10~TeV; Sec.~\ref{sec:results_threshold}), brings in the showers that its steep spectrum puts at a few TeV.
The 68\% interval of $\fE{\mu}$ narrows by a third.
Neutron decay is then ruled out at 95\%~C.L., but muon damping is not ruled out even at 68\%~C.L.
The steady TXS~0506+056 barely gains, since its harder spectrum already puts far more of its neutrinos above the published thresholds.
For it, the measurement is limited by how faint the source is.

%%%%%%%%%%%%%%%%%%%%%%%%%%%%%%%%%%%%%%%%%%%%%%%%%%%%%%%%
%%%%%%%%%%%%%%%%%%%%%%%%%%%%%%%%%%%%%%%%%%%%%%%%%%%%%%%%

%%%%%%%%%%%%%%%%%%%%%%%%%%%%%%%%%%%%%%%%%%%%%%%%%%%%%%%%
\subsection{A flare}
\label{sec:results_flare}

\begin{figure*}[t]
  \centering
  \includegraphics[width=\textwidth]{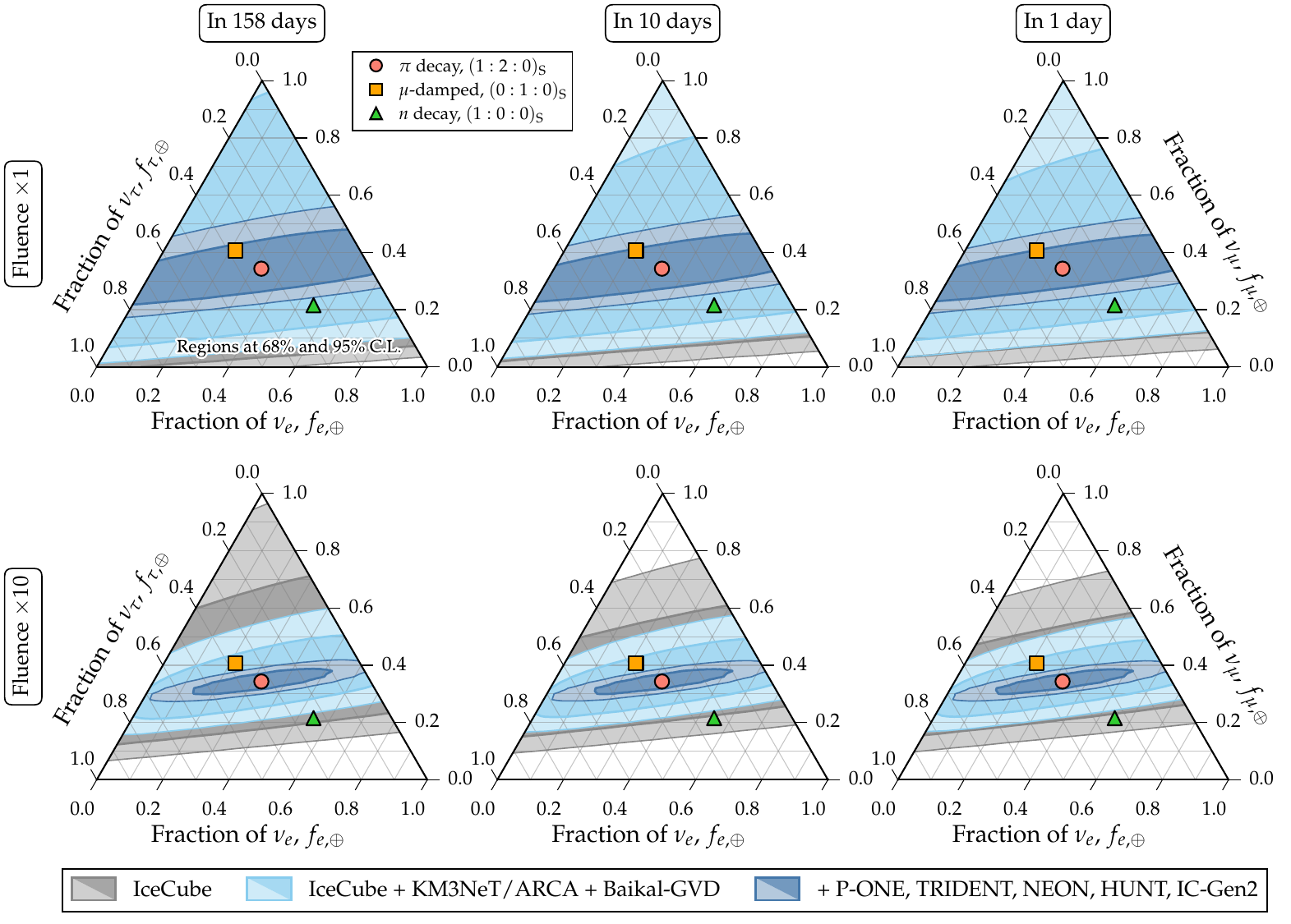}
  \caption{\label{fig:flares}\textbf{\textit{Flavor composition of a TXS~0506+056-like flare, brighter and shorter.}}
  For a true pion-decay composition, every systematic uncertainty, and the published shower selections.
  Fluence $\times1$ and 158~days are those of the 2014--15 flare of TXS~0506+056.
  A brighter flare shrinks the regions far more than a shorter one does.
  Shortening the window only reduces the background, of which the showers of the 2014--15 flare already have little.
  See Sec.~\ref{sec:sources} for details.}
\end{figure*}

Figure~\ref{fig:flares} shows the flavor composition that the telescopes could measure from the 2014--15 flare of TXS~0506+056 and from one ten times brighter, with their fluence delivered over 158 (the duration analyzed by IceCube~\cite{IceCube:2018cha}), 10, or 1~days.
\textbf{With all eight telescopes, the 2014--15 flare rules out neutron decay at 95\%~C.L.\ within its 158~days, although it cannot rule out muon damping.}
IceCube alone and the existing telescopes rule out neither (Table~\ref{tab:headline}).

The flare is measured more precisely than NGC~1068 is in ten years, because its showers have almost no background.
In its 158~days, it yields about 40 showers in the eight telescopes, slightly more than NGC~1068 does in ten years.
Within the region that holds half of them, HUNT sees 13 against about one background event, where for NGC~1068 it sees 8 against about 23.

Because the background is so small, the uncertainty shrinks with the fluence, $F$, as $1/\sqrt{F}$, as for a counting experiment free of background: ten times the fluence narrows the 68\% interval of the $\nu_\mu$ fraction by a factor of 3.2, from $\pm0.09$ to $\pm0.03$.
At $\pm0.09$, the $\nu_\mu$ fraction of the 2014--15 flare is measured about as precisely as IceCube measures that of the diffuse flux today, $\pm0.10$ (\figu{money_plot}).
\textbf{Ruling out muon damping at 95\%~C.L.\ takes a flare about four times brighter than that of 2014--15.}
\textbf{For one ten times brighter, even the existing telescopes rule out neutron decay at 95\%~C.L.}
Delivering the same fluence in 10 or 1~days, instead of 158, narrows the intervals by at most about a fifth, because there is little background left to remove.
A flare that gives IceCube as many tracks as that of 2014--15, but whose spectrum is suppressed below 30~TeV, is measured more precisely still, its $\nu_\mu$ fraction to $\pm0.06$, since more of its neutrinos lie above the shower thresholds~\cite{NuSourceFlavorRepo}.

%%%%%%%%%%%%%%%%%%%%%%%%%%%%%%%%%%%%%%%%%%%%%%%%%%%%%%%%
%%%%%%%%%%%%%%%%%%%%%%%%%%%%%%%%%%%%%%%%%%%%%%%%%%%%%%%%

%%%%%%%%%%%%%%%%%%%%%%%%%%%%%%%%%%%%%%%%%%%%%%%%%%%%%%%%
\subsection{Adding telescopes, lowering shower thresholds}
\label{sec:results_threshold}

\begin{figure}[t]
  \centering
  \includegraphics[width=\columnwidth]{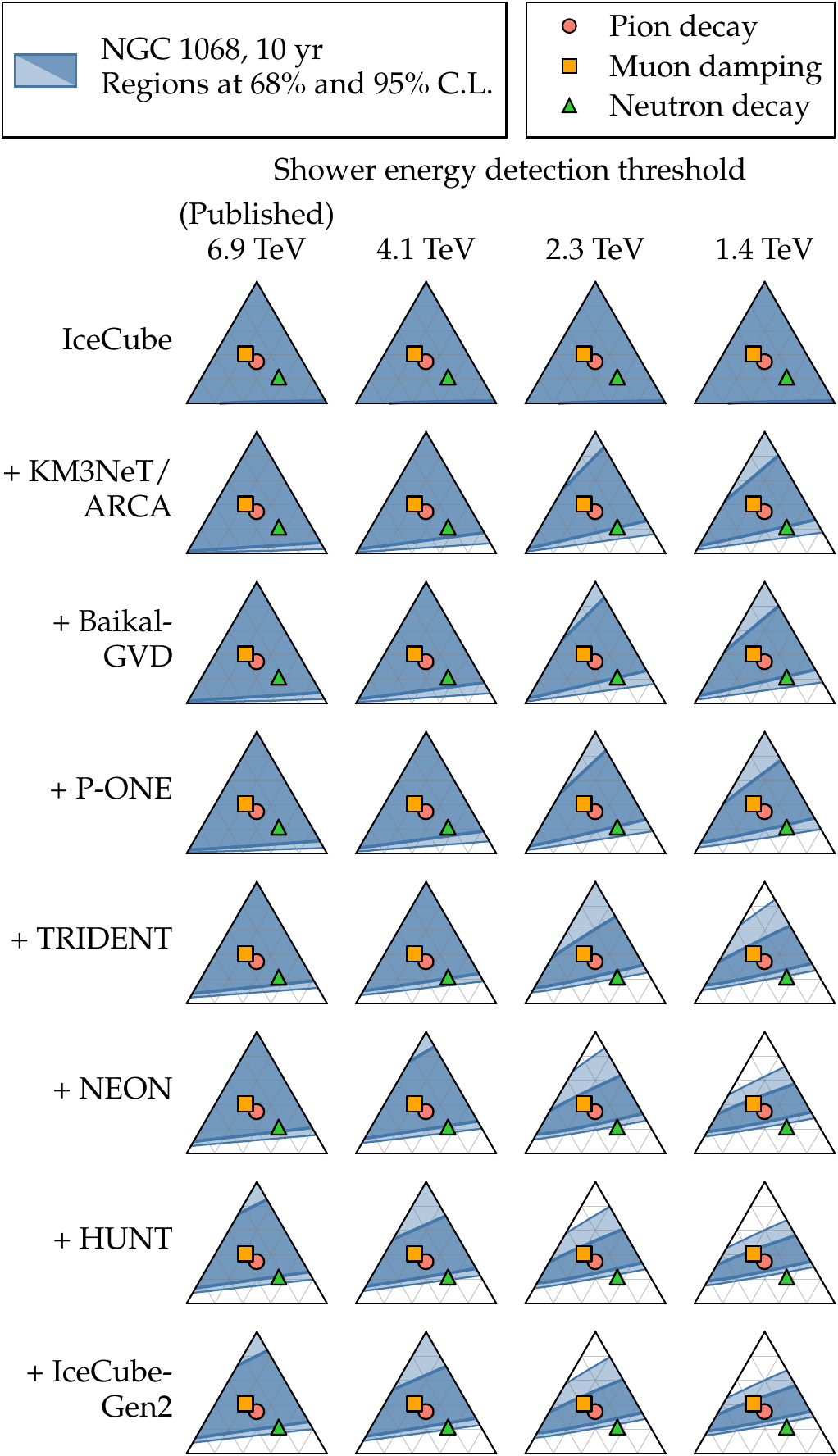}
  \caption{\label{fig:array}\textbf{\textit{What each telescope and a lower shower threshold add, NGC~1068.}}
  For a true pion-decay composition, every systematic uncertainty, and 10 years of data from each telescope.
  Each row adds one more telescope.
  Each column lowers the shower thresholds of the water telescopes by a common factor and is labeled by KM3NeT/ARCA's threshold for horizontal showers.
  HUNT, already at 10~TeV, IceCube, and IceCube-Gen2 keep their published thresholds.
  Lowering the thresholds shrinks the region nearly as much as the five planned telescopes do.
  See Sec.~\ref{sec:results_threshold} for details.}
\end{figure}

Figure~\ref{fig:array} shows how the measurement for NGC~1068 improves as telescopes are added and as their shower thresholds are lowered.
We define the shower threshold of a telescope as the deposited energy at which its shower selection is half efficient for horizontal showers.
To lower it, we move the turn-on of each water telescope's selection down in energy by a common factor, keeping its steepness.
The threshold of HUNT, already at 10~TeV, and those of IceCube and IceCube-Gen2 stay as published.

At low energies, the shower selections of KM3NeT/ARCA and IceCube are limited by atmospheric muons that leave little light as they enter the telescope and mimic a shower~\cite{KM3NeT:2024paj, IceCube:2025ewu}.
To reject them, ARCA keeps showers of a few TeV only if they look least like muons; IceCube keeps them only if they begin deep inside the telescope.
Our lower thresholds assume that this rejection works as well at lower energies: the muons that a selection admits grow only in proportion to the showers that it keeps.
Below the lowest energy at which a telescope publishes its pointing and energy precision, we hold both fixed, although both worsen as showers become fainter.
The results with lower thresholds show what such improved selections would achieve.

With the published thresholds, the allowed regions shrink appreciably only once the large water telescopes, TRIDENT, NEON, and HUNT, join.
HUNT contributes the most: alone, it measures NGC~1068, the steady TXS~0506+056, and the 2014--15 flare more precisely than the six telescopes above it in \figu{array}.
IceCube-Gen2 changes little for NGC~1068, because the showers of its new strings are selected only above about 67~TeV.

For NGC~1068, lowering the thresholds helps about as much as adding the planned telescopes: at 1.4~TeV, the three existing telescopes alone nearly match what all eight achieve with the published thresholds.
The gain is large because the flux of NGC~1068 falls steeply, $\propto E^{-3.4}$: cutting the threshold to a third multiplies the number of its neutrinos above it by 14.
\textbf{With all eight telescopes, NGC~1068 rules out neutron decay at 68\%~C.L.\ with the published thresholds, and at 95\%~C.L.\ once the thresholds fall below about 3~TeV, less than half of the published ones.}
(The existing telescopes alone rule it out only at 68\%~C.L., once the thresholds fall below about 1.9~TeV.)
At 1.4~TeV, the lowest that we consider, the 68\% interval of $\fE{\mu}$ is 40\% narrower than with the published thresholds, but muon damping still lies inside the 68\% region.
Lower thresholds also make the result depend less on HUNT: at 2.3~TeV, the existing telescopes with P-ONE, TRIDENT, and NEON already rule out neutron decay at 95\%~C.L.

For the 2014--15 flare, in contrast, lowering the thresholds to 1.4~TeV narrows the 68\% interval of $\fE{\mu}$ by only about 5\%, because its harder spectrum already places its showers above the published thresholds.
Appendix~\ref{app:further} shows how the tests of muon damping, neutron decay, and a composition with no $\nu_\tau$ at Earth improve with the threshold, for both sources and each set of telescopes.

%%%%%%%%%%%%%%%%%%%%%%%%%%%%%%%%%%%%%%%%%%%%%%%%%%%%%%%%
%%%%%%%%%%%%%%%%%%%%%%%%%%%%%%%%%%%%%%%%%%%%%%%%%%%%%%%%

%%%%%%%%%%%%%%%%%%%%%%%%%%%%%%%%%%%%%%%%%%%%%%%%%%%%%%%%
\subsection{Stacks and populations}
\label{sec:results_stacks}

\begin{figure*}[t]
  \centering
  \includegraphics[width=\textwidth]{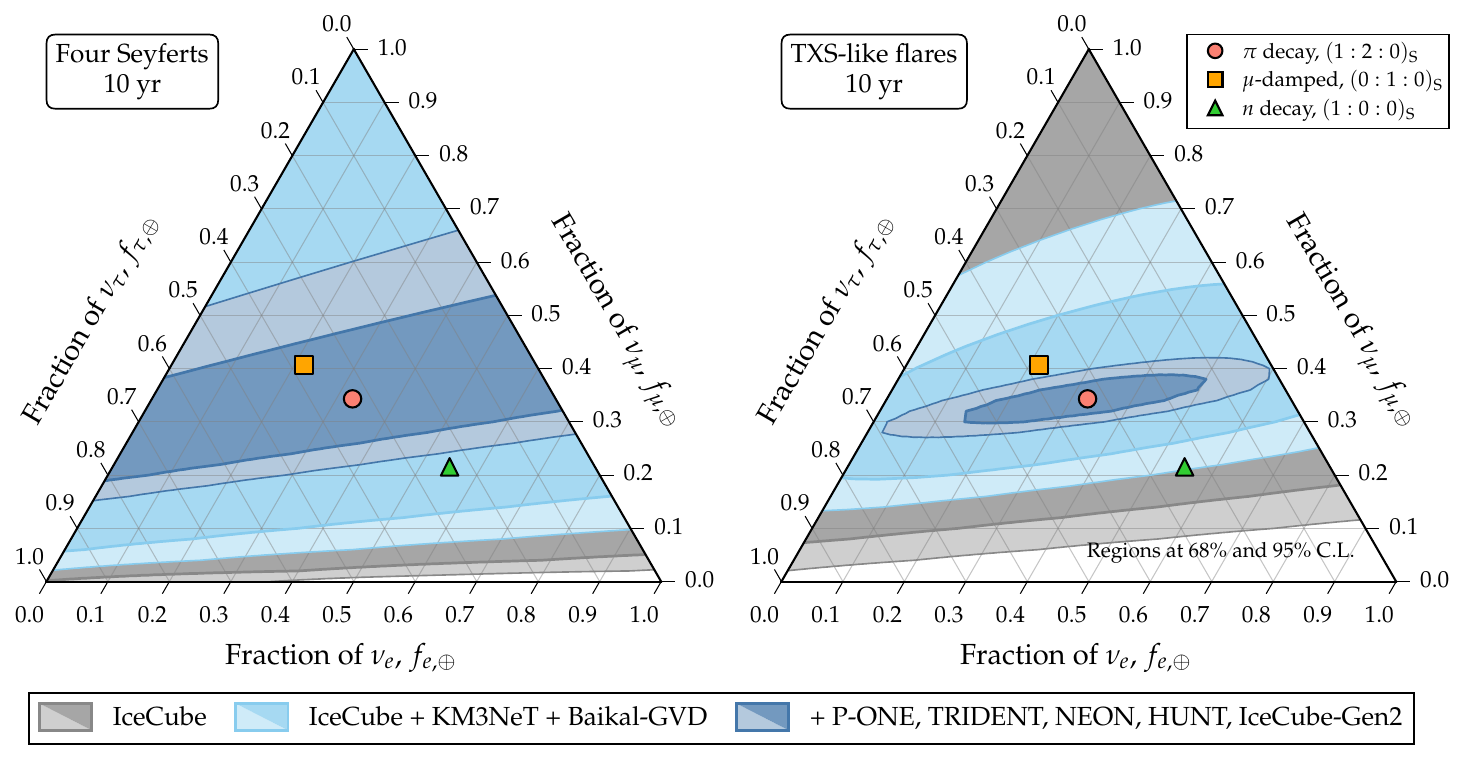}
  \caption{\label{fig:stacks}\textbf{\textit{Flavor composition of stacked sources.}}
  For a true pion-decay composition and every systematic uncertainty.
  Each stack is fitted as a whole, its sources sharing one flavor composition and one set of nuisance parameters.
  \textit{Left:} NGC~1068, NGC~4151, CGCG~420-015, and NGC~3079, each with IceCube's fitted spectral index and number of events~\cite{IceCube:2025gdd}.
  \textit{Right:} flares like that of TXS~0506+056 in 2014--15, from a hundredth to thirty times its fluence, whose number above a fluence $F$ falls as $F^{-3/2}$, with one at least as bright as it in ten years.
  With all eight telescopes, the Seyfert stack rules out neutron decay at 95\%~C.L., as NGC~1068 alone cannot.
  The population of flares also rules out muon damping.
  See Secs.~\ref{sec:sources} and~\ref{sec:statistics_earth} for details.}
\end{figure*}

Figure~\ref{fig:stacks} shows what stacking several sources achieves.
For the four Seyfert galaxies, the existing telescopes rule out no benchmark flavor composition.
All eight rule out neutron decay at 95\%~C.L., which NGC~1068 alone cannot, but not muon damping.
\textbf{For a population of flares like that of TXS~0506+056 over ten years, the existing telescopes rule out neutron decay at 68\%~C.L.}
All eight rule out muon damping at 95\%~C.L., as well as a composition with no $\nu_\tau$ at Earth.

For $N$ sources like NGC~1068 spread over the sky, the uncertainty shrinks nearly as $1/\sqrt{N}$, as it would for independent measurements without shared systematic uncertainties.
About 25 such sources would rule out muon damping at 95\%~C.L.~\cite{NuSourceFlavorRepo}.
In the Seyfert stack, the three galaxies added to NGC~1068 narrow the 68\% interval of $\fE{\mu}$ by almost half.

\textbf{Most of what the population measures comes from flares fainter than that of 2014--15, down to 1\% of its fluence.}
On their own, the flares at least as bright as that of 2014--15 would measure the composition half as precisely as the whole population.
Those brighter than a tenth of its fluence would measure it three quarters as precisely (estimated from the tests of muon damping and neutron decay, as in \figu{variants}).
Each flare, almost free of background, adds information in proportion to its fluence (Sec.~\ref{sec:results_flare}).
Because the number of flares grows faster than their fluence falls, the many faint flares outweigh the few bright ones.
Using them requires knowing when and where each flare occurs, as we assume, for instance from its electromagnetic emission.
Most of them would be hard to spot in IceCube: 97\% are fainter than a tenth of the 2014--15 flare and would each give it fewer than two tracks.
A population with spectra suppressed below 30~TeV is measured more precisely still (Table~\ref{tab:headline}).

%%%%%%%%%%%%%%%%%%%%%%%%%%%%%%%%%%%%%%%%%%%%%%%%%%%%%%%%
%%%%%%%%%%%%%%%%%%%%%%%%%%%%%%%%%%%%%%%%%%%%%%%%%%%%%%%%

%%%%%%%%%%%%%%%%%%%%%%%%%%%%%%%%%%%%%%%%%%%%%%%%%%%%%%%%
\subsection{What we learn about the sources}
\label{sec:results_sources}

\subsubsection{The composition at the source}
\label{sec:results_fes}

\begin{figure}[t]
  \centering
  \includegraphics[width=\columnwidth]{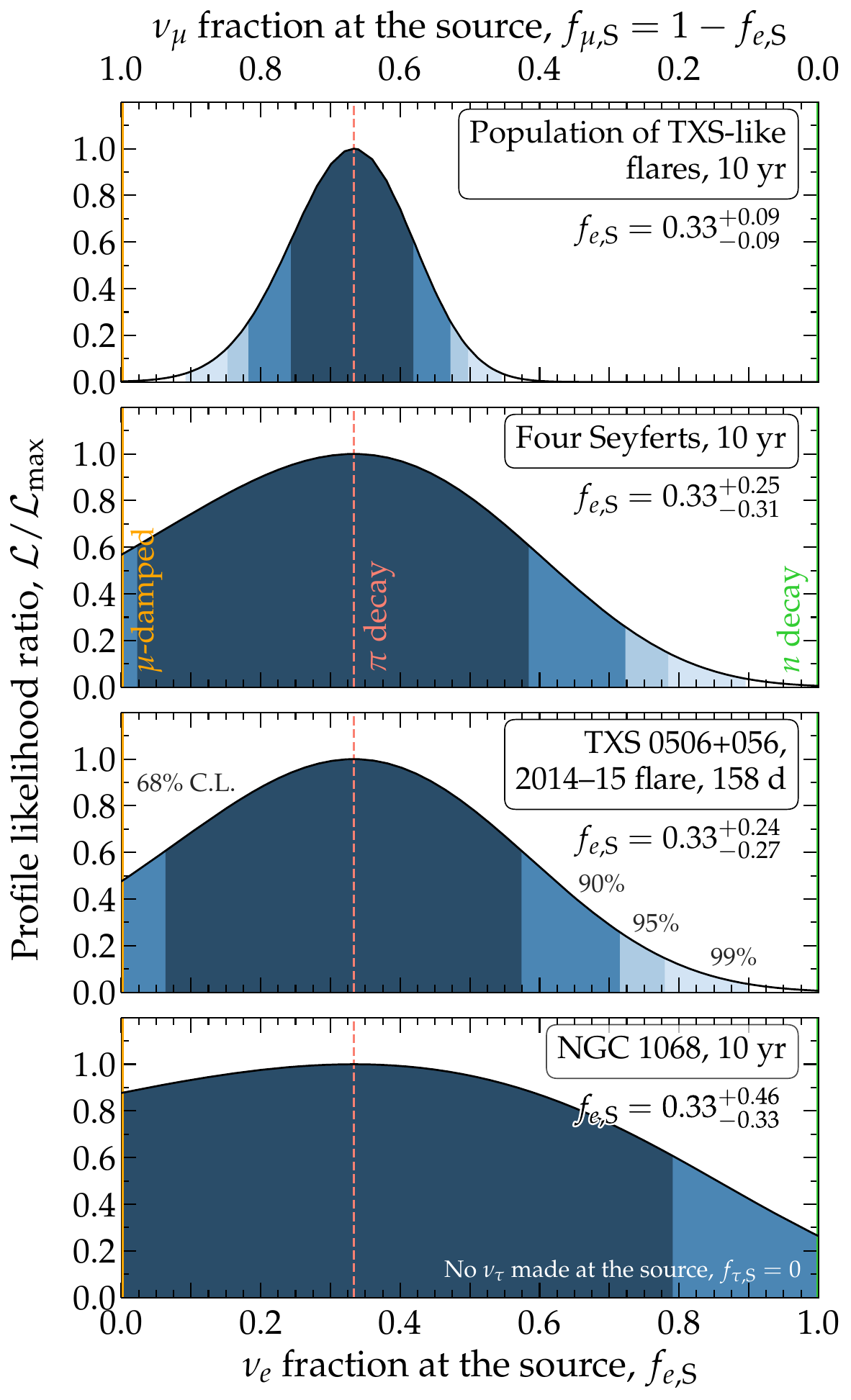}
  \caption{\label{fig:source_nue}\textbf{\textit{The $\nu_e$ fraction at the source.}}
  For a true pion-decay composition, $\fS{e} = 1/3$, every systematic uncertainty, and all eight telescopes.
  The profile likelihood ratio is $\mathcal{L}/\mathcal{L}_{\rm max} = e^{-\Delta\chi^2/2}$, with $\Delta\chi^2(\fS{e})$ from \equ{dchi2fes}.
  Each panel quotes the 68\%~C.L.\ interval of $\fS{e}$.
  Only the population of flares rules out both muon damping and neutron decay at 95\%~C.L.
  See Sec.~\ref{sec:statistics_fes} for details.}
\end{figure}

Figure~\ref{fig:source_nue} shows how well all eight telescopes would measure the $\nu_e$ fraction at the source, $\fS{e}$ (Sec.~\ref{sec:statistics_fes}).
NGC~1068 leaves $\fS{e}$ almost free.
The 2014--15 flare and the Seyfert stack exclude values near 1 (neutron decay) at 95\%~C.L.\ and near 0 (muon damping) only at 68\%~C.L.; only the population of flares excludes both at 95\%~C.L.
Since $\fS{e}$ is a single parameter, its levels, 1 and 3.84, are lower than the 2.30 and 6.18 of the flavor triangle (Sec.~\ref{sec:statistics_earth}).
This is why the flare and the Seyfert stack exclude muon damping at 68\%~C.L., although their 68\% regions in the triangle (Secs.~\ref{sec:results_flare} and \ref{sec:results_stacks}) contain it.

The diffuse flux, the only one whose $\fS{e}$ has been inferred so far, is the reference for these measurements.
IceCube's 11.4 years of data place its $\fS{e}$ within 0.06--0.53 (68\% credible interval)~\cite{IceCube:2025ole}.
All eight telescopes would measure it to within about $\pm0.04$ (68\%~C.L.)~\cite{Bustamante:2026knw}.
With the same telescopes, the 2014--15 flare and the Seyfert stack would reach about the precision of IceCube's present measurement of the diffuse flux, but NGC~1068 would not.
The population of flares would surpass that precision, but its measurement would still be about half as precise as that of the diffuse flux with all eight telescopes.

%%%%%%%%%%%%%%%%%%%%%%%%%%%%%%%%%%%%%%%%%%%%%%%%%%%%%%%%
%%%%%%%%%%%%%%%%%%%%%%%%%%%%%%%%%%%%%%%%%%%%%%%%%%%%%%%%

\subsubsection{The magnetic field}
\label{sec:results_bfield}

\begin{figure*}[t]
  \centering
  \includegraphics[width=\textwidth]{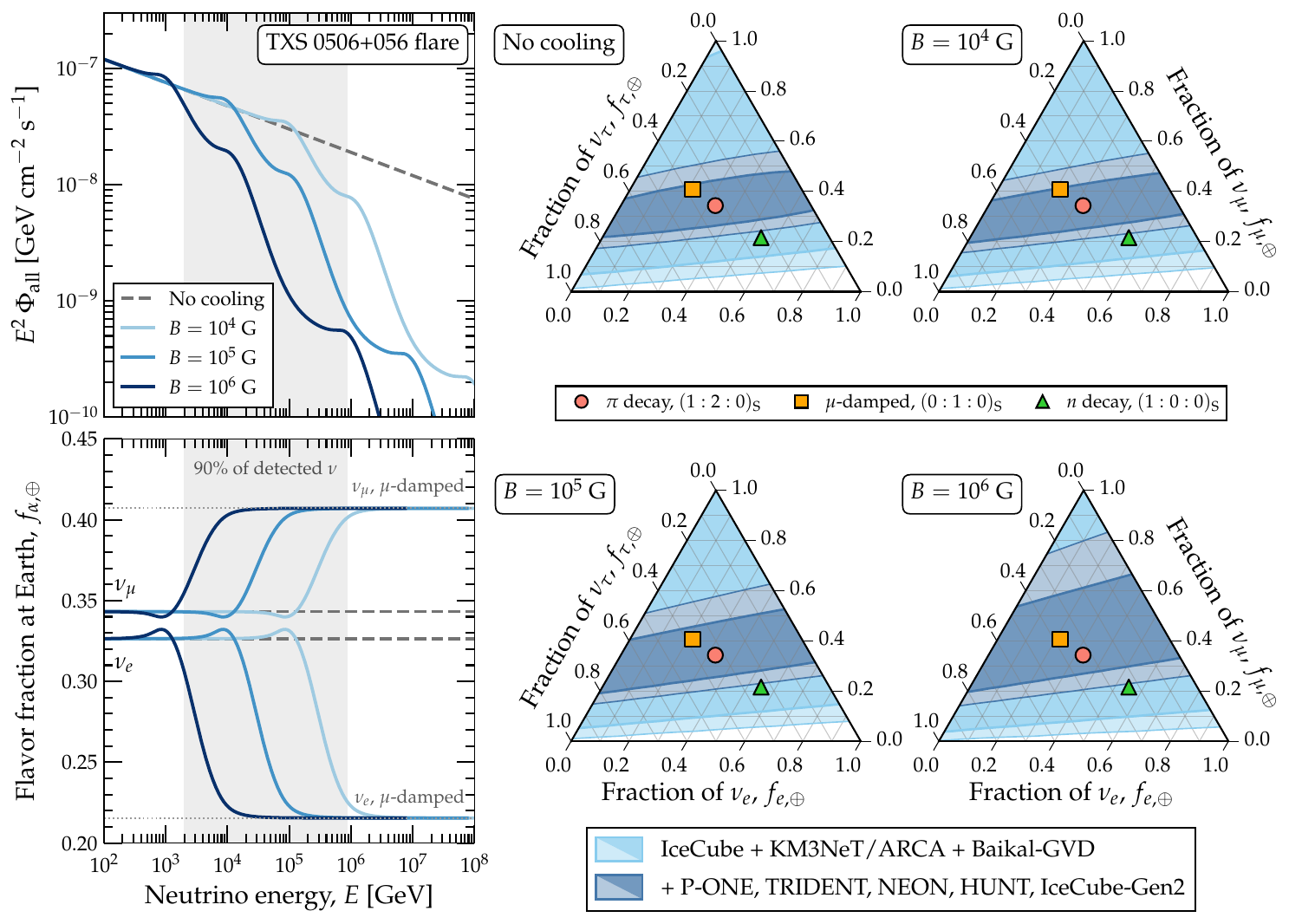}
  \caption{\label{fig:cooled_flare}\textbf{\textit{Synchrotron cooling in the source and the flavor composition measured, 2014--15 flare of TXS~0506+056.}}
  \textit{Left:} all-flavor flux and flavor fractions at Earth, for the same pions produced, without cooling and with magnetic fields that put $E_c$ [\equ{ecrit}] at about 200, 20, and 2~TeV.
  The shading holds 90\% of the neutrinos that all eight telescopes detect.
  \textit{Right:} flavor composition measured by fitting one composition, constant in energy, to the cooled flare, with every systematic uncertainty.
  The measured composition moves only when $E_c$ lies below most detected neutrinos.
  See Sec.~\ref{sec:flavor} and Appendix~\ref{app:cooling} for details.}
\end{figure*}

Figure~\ref{fig:cooled_flare} shows what cooling does to the 2014--15 flare.
A composition fitted as constant in energy registers the change from pion decay to muon damping only if most detected neutrinos lie above $E_c$.
At $B = 10^4$~G ($E_c \approx 200$~TeV), the measured region barely moves; at $10^5$ and $10^6$~G, it moves toward lower $\nu_e$ fractions but still contains pion decay.

\begin{figure}[t]
  \centering
  \includegraphics[width=\columnwidth]{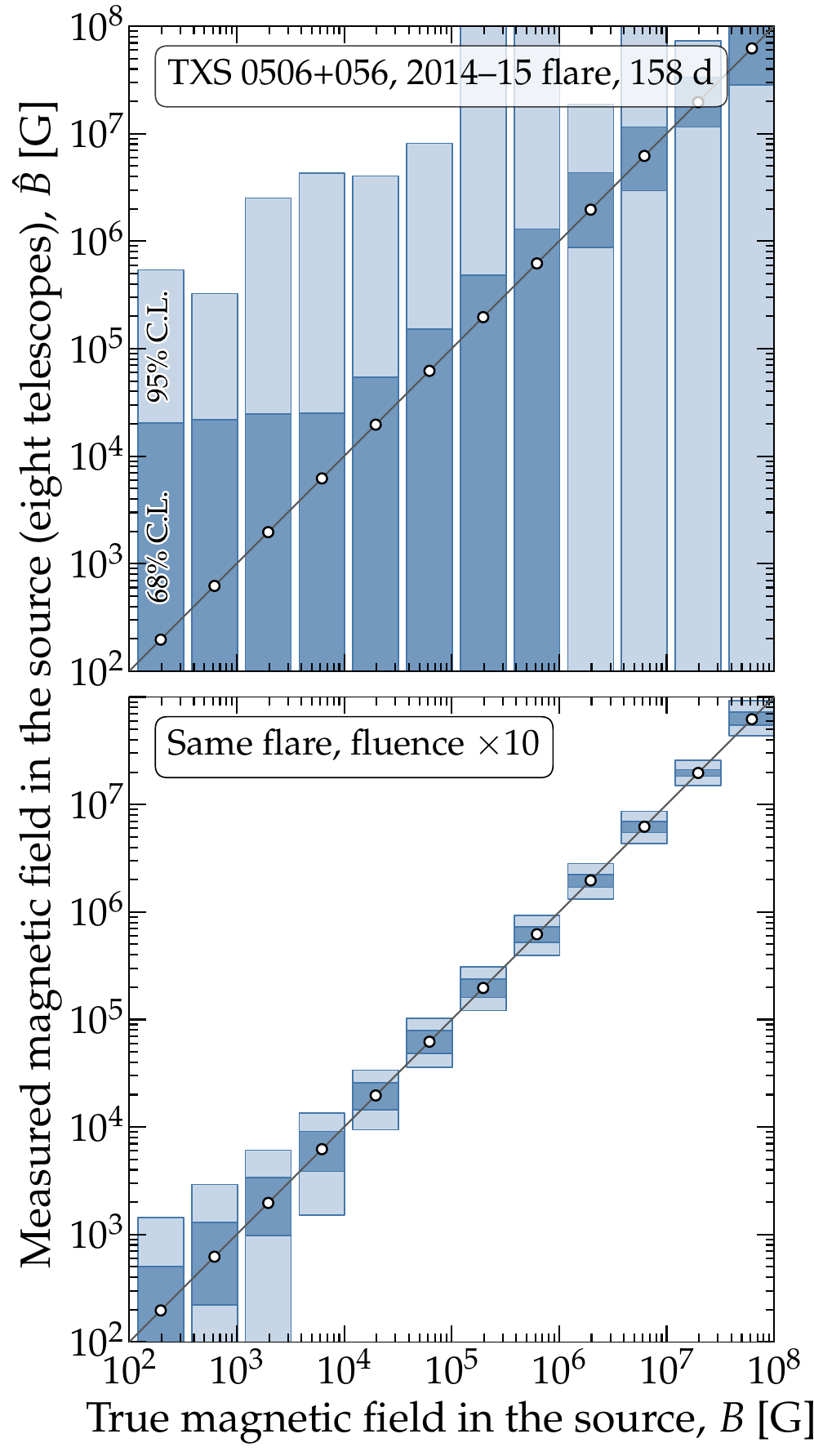}
  \caption{\label{fig:bfield}\textbf{\textit{The magnetic field in a flaring source, measured against the true one.}}
  Ranges of the field measured from the fitted critical energy, for all eight telescopes, every systematic uncertainty, and an intrinsic spectrum free to bend.
  Ten times the fluence lowers the weakest field measured more than a thousandfold.
  The existing telescopes alone (not shown) measure the brighter flare's field only above about $2\times10^6$~G.
  See Sec.~\ref{sec:statistics_bfield} for details.}
\end{figure}

Figure~\ref{fig:bfield} shows the field measured from the fitted $E_c$, $\hat{B}$, against the true one, $B$ (Sec.~\ref{sec:statistics_bfield}), for the 2014--15 flare and for one ten times brighter.
With its intrinsic spectrum free to bend, the 2014--15 flare measures only fields above about $2\times10^6$~G.
There, $E_c$ lies below almost all of the detected neutrinos, so cooling changes their flavor, which no bend of the intrinsic spectrum can mimic.
At weaker fields, cooling changes the flavor of fewer detected neutrinos and shows mainly in the spectrum, where a bend of the intrinsic spectrum can mimic most of its effect (Appendix~\ref{app:statistics}).
If the intrinsic spectrum were known, the flare would measure the field from about $6\times10^3$~G (not shown).
Ten times brighter, the flare measures the field from about $6\times10^2$~G even with its intrinsic spectrum free to bend.
NGC~1068 (not shown) measures the field at almost no true value, including the field of about $10^7$~G proposed in \Ref~\cite{Blanco:2025zqo}.
Even with its intrinsic spectrum known, a source without cooling is disfavored by at most about one standard deviation.

For the diffuse flux, earlier analyses of IceCube data pointed to strong fields in the sources from the lack of events well above a PeV~\cite{Winter:2013cla} and limited their average field from above~\cite{Bustamante:2020bxp}.
All eight telescopes would detect cooling in the extragalactic sources at three standard deviations for average fields above about $10^4$~G~\cite{Bustamante:2026knw}.
These tests concern the average field of a population, whereas a flare measures the field of one identified source.

%%%%%%%%%%%%%%%%%%%%%%%%%%%%%%%%%%%%%%%%%%%%%%%%%%%%%%%%
%%%%%%%%%%%%%%%%%%%%%%%%%%%%%%%%%%%%%%%%%%%%%%%%%%%%%%%%

%%%%%%%%%%%%%%%%%%%%%%%%%%%%%%%%%%%%%%%%%%%%%%%%%%%%%%%%
%%%%%%%%%%%%%%%%%%%%%%%%%%%%%%%%%%%%%%%%%%%%%%%%%%%%%%%%

%%%%%%%%%%%%%%%%%%%%%%%%%%%%%%%%%%%%%%%%%%%%%%%%%%%%%%%%
\subsection{Robustness}
\label{sec:results_robustness}

Where no collaboration has published part of a telescope's response, we made a choice.
We test 22 alternatives, each changed alone (\figu{variants}).
For 19 of them, the uncertainty of the measurement with all eight telescopes changes by 3\% or less for every source.
Of the other three, reading TRIDENT's effective areas as the sum of those of neutrinos and antineutrinos, instead of their average, widens it by up to 6\%.
The last two replace the shower pointing of P-ONE and HUNT, which we take from ARCA's water pointing, with the wider pointing of TRIDENT or with IceCube's ice pointing.
They widen the uncertainty by up to 31\% and 48\%, respectively.
This choice matters most because HUNT dominates the measurement (Sec.~\ref{sec:results_threshold}).
It matters least for the flare, which has almost no background.

Double cascades barely affect the tests of muon damping and neutron decay, but they are needed for the test of a composition with no $\nu_\tau$ at Earth: without them, the $\nu_\tau$ fraction near zero is measured about three times less precisely for the steady TXS~0506+056 and the flare.
This test rests on the identification of double cascades that five of the eight telescopes take from IceCube.
ARCA, P-ONE, NEON, and HUNT have published none; Baikal-GVD's own is less pure (Appendix~\ref{app:gvd}).

%%%%%%%%%%%%%%%%%%%%%%%%%%%%%%%%%%%%%%%%%%%%%%%%%%%%%%%%
%%%%%%%%%%%%%%%%%%%%%%%%%%%%%%%%%%%%%%%%%%%%%%%%%%%%%%%%
\section{Summary and outlook}
\label{sec:summary}

The flavor composition of high-energy astrophysical neutrinos tells whether they come from pion decays, from pion decays whose muons lose their energy in a strong magnetic field before decaying (muon damping), or from neutron decays.
All its measurements so far come from the diffuse flux, which averages it over sources whose kinds, numbers, and redshifts are largely unknown.
IceCube has now seen neutrinos from a steady source, the Seyfert galaxy NGC~1068, and from a flare of the blazar TXS~0506+056.
We have forecast in detail, for the first time, how precisely IceCube and seven telescopes being built or planned could measure, on their own and together, the flavor composition of individual sources.

Once complete, the three telescopes that take data today, IceCube, KM3NeT/ARCA, and Baikal-GVD, would rule out neutron decay at 95\%~C.L.\ for a flare ten times as bright as that of TXS~0506+056 in 2014--15.
They would measure its $\nu_\mu$ fraction to about $\pm0.10$, as IceCube does today for the diffuse flux, but would rule out neither muon damping nor neutron decay for the sources seen so far.
\textbf{All eight telescopes together could rule out neutron decay at 95\%~C.L.\ for the 2014--15 flare itself and, if most telescopes in water selected showers from about 3~TeV (below today's thresholds), for NGC~1068.}
\textbf{Ruling out muon damping would take a flare about four times as bright as that of 2014--15, or many sources stacked.}

The limit is set by showers, the events made mostly by $\nu_e$ and $\nu_\tau$, which a source yields in small numbers and whose poorly measured directions mix them with atmospheric background.
Muon damping is the harder case, because its $\nu_\mu$ fraction at Earth differs from that of pion decay by only 0.06, but all eight telescopes would measure that fraction to within $\pm0.24$ for NGC~1068 and $\pm0.15$ for the steady TXS~0506+056, at 68\%~C.L.

\textbf{For NGC~1068, most of whose neutrinos lie below the energies at which showers are now selected, selecting fainter showers helps nearly as much as building the planned telescopes.}
Stacking several sources together also helps: with all eight telescopes, four Seyfert galaxies would rule out neutron decay at 95\%~C.L.
About 25 sources like NGC~1068, or ten years of flares like that of TXS~0506+056, would rule out muon damping too.

The measured composition would also constrain two properties of the source.
First, if the source makes no $\nu_\tau$, as in pion decay, muon damping, and neutron decay, the composition at Earth determines the fraction of $\nu_e$ that the source makes.
With all eight telescopes, the 2014--15 flare and the four Seyfert galaxies would measure this fraction about as precisely as IceCube now measures it for the diffuse flux.
Second, in a strong magnetic field, muons above a certain energy lose most of their energy before decaying, so the composition changes from pion decay to muon damping above that energy.
Since that energy falls as the field grows, it measures the field.
With all eight telescopes, the 2014--15 flare would measure fields above about $10^6$~G; a flare ten times brighter would measure fields down to about 600~G.

Our results for fainter showers assume that the telescopes would still reject the atmospheric muons that mimic them.
Publishing how many showers of each flavor the telescopes select, how precisely they measure their directions and energies, and how efficiently they identify $\nu_\tau$ would replace most of our assumptions.
Such measurements also call for analyzing the data of all telescopes together, as \Refs~\cite{Schumacher:2021hhm, Schumacher:2025qca} have proposed for discovering sources and \Refs~\cite{Testagrossa:2023ukh, Burgos-Mondejar:2026ikk} for measuring the flavor composition of ultra-high-energy neutrinos.

Two advances could improve on these forecasts.
First, more precise shower directions, on which our forecasts depend most (Sec.~\ref{sec:results_robustness}), would shrink the patch of sky kept around a source and the atmospheric background in it.
Our forecasts already include the more precise shower directions of telescopes in water, where light scatters less than in ice, but better reconstructions could still improve on the few degrees that we assume~\cite{Sudoh:2023qrz}.
In ice, IceCube has recently made the directions of its showers 1.5--2 times more precise by describing better how light travels through its ice~\cite{IceCube:2026plr}.
Second, our forecasts tell $\nu_\tau$ from $\nu_e$ mainly through rare events in which a $\nu_\tau$ and its tau make two separate showers.
Two other signs could tell them apart: echoes, the delayed light from the decays of muons and the captures of neutrons, which is brighter on average in showers made by $\nu_\tau$ than by $\nu_e$~\cite{Li:2016kra, Steuer:2017tca, Farrag:2023jut, IceCube:2025paj}, and the split of energy between the muon and the initial shower in events that start inside the telescope~\cite{Wen:2026ngx}.

Measuring individual sources would also allow a comparison that the diffuse flux cannot.
Comparing the compositions of several sources with one another and with that of the diffuse flux would show whether all of them make their neutrinos in the same way, or whether the diffuse flux averages over different ways of making them.
The flavor composition would then show how high-energy neutrinos are made source by source, rather than on average over unknown sources.

\begin{acknowledgments}
MB is supported by {\sc Villum Fonden} under project no.~29388.
This work used the Tycho supercomputer hosted at the SCIENCE High Performance Computing Center at the University of Copenhagen.
During the preparation of this work, the author used Claude for research assistance in code development, numerical auditing, figure preparation, and editorial revision.
All scientific judgments, validation decisions, and responsibility for the manuscript remain with the author.
\end{acknowledgments}

%%%%%%%%%%%%%%%%%%%%%%%%%%%%%%%%%%%%%%%%%%%%%%%%%%%%%%%%
%%%%%%%%%%%%%%%%%%%%%%%%%%%%%%%%%%%%%%%%%%%%%%%%%%%%%%%%
\appendix
\counterwithin{figure}{section} \counterwithin{table}{section} \renewcommand{\thefigure}{\thesection.\arabic{figure}} \renewcommand{\thetable}{\thesection.\arabic{table}} \renewcommand{\theHfigure}{app.\thesection.\arabic{figure}} \renewcommand{\theHtable}{app.\thesection.\arabic{table}}

%%%%%%%%%%%%%%%%%%%%%%%%%%%%%%%%%%%%%%%%%%%%%%%%%%%%%%%%
%%%%%%%%%%%%%%%%%%%%%%%%%%%%%%%%%%%%%%%%%%%%%%%%%%%%%%%%
\section{Building the responses}
\label{app:responses}

%%%%%%%%%%%%%%%%%%%%%%%%%%%%%%%%%%%%%%%%%%%%%%%%%%%%%%%%
\begin{figure*}[t]
  \centering
  \includegraphics[width=\textwidth]{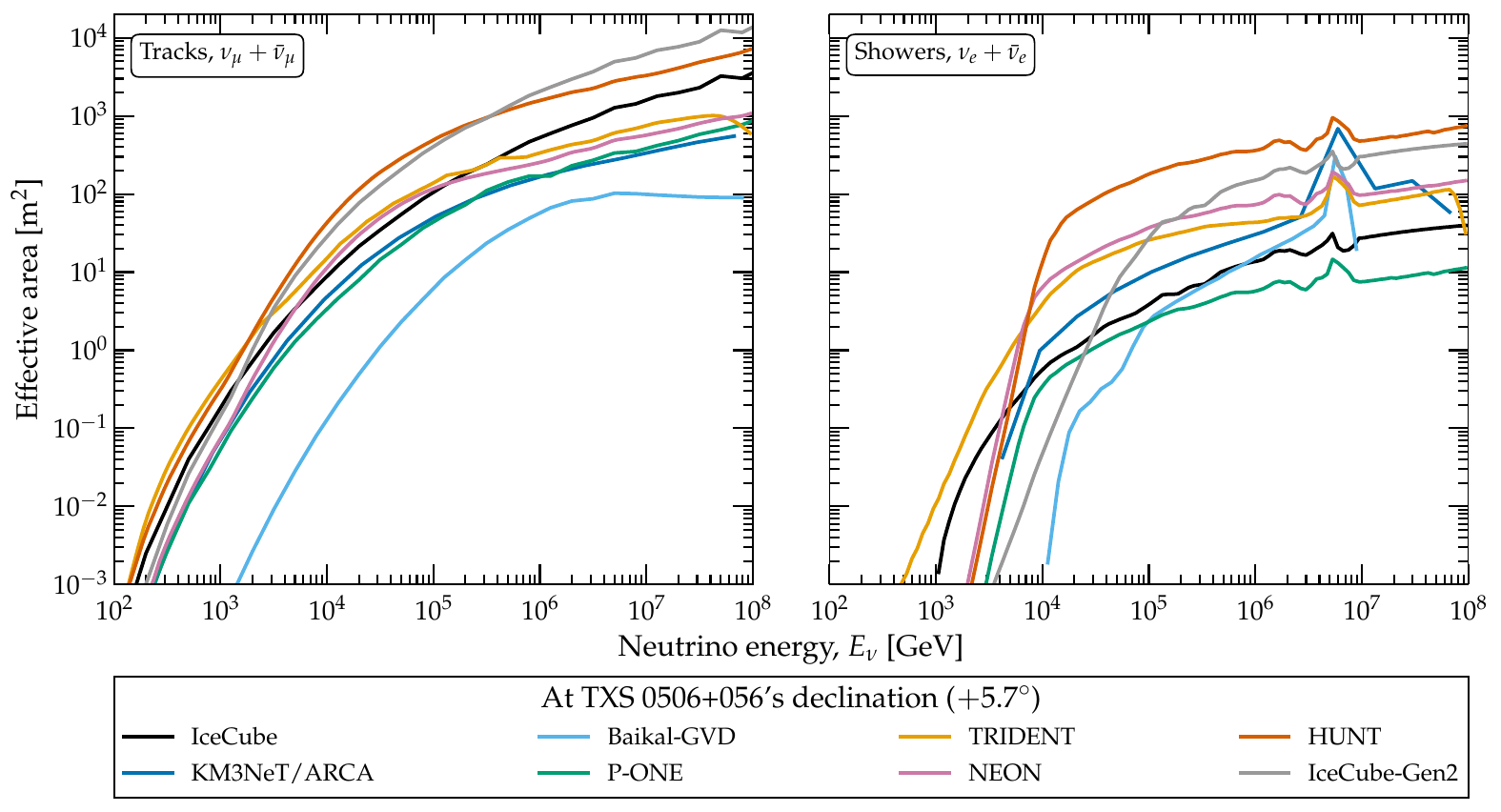}
  \caption{\label{fig:responses}\textbf{\textit{Effective areas of the eight telescopes.}}
  At the declination of TXS~0506+056, averaged over a day and over $\nu$ and $\bar\nu$, inside the measured energies and angles that each sample analyzes.
  Above 10~TeV, each telescope's track area exceeds its shower area, because a muon made far outside a telescope can still reach it, whereas a shower must start inside it.
  Only near the Glashow resonance~\cite{Glashow:1960zz}, $\bar\nu_e + e^- \to W^-$ at 6.3~PeV, are the shower areas of KM3NeT/ARCA and Baikal-GVD larger.
  See Appendix~\ref{app:telescopes} for each telescope.}
\end{figure*}
%%%%%%%%%%%%%%%%%%%%%%%%%%%%%%%%%%%%%%%%%%%%%%%%%%%%%%%%

%%%%%%%%%%%%%%%%%%%%%%%%%%%%%%%%%%%%%%%%%%%%%%%%%%%%%%%%
\begin{figure*}[t]
  \centering
  \includegraphics[width=\textwidth]{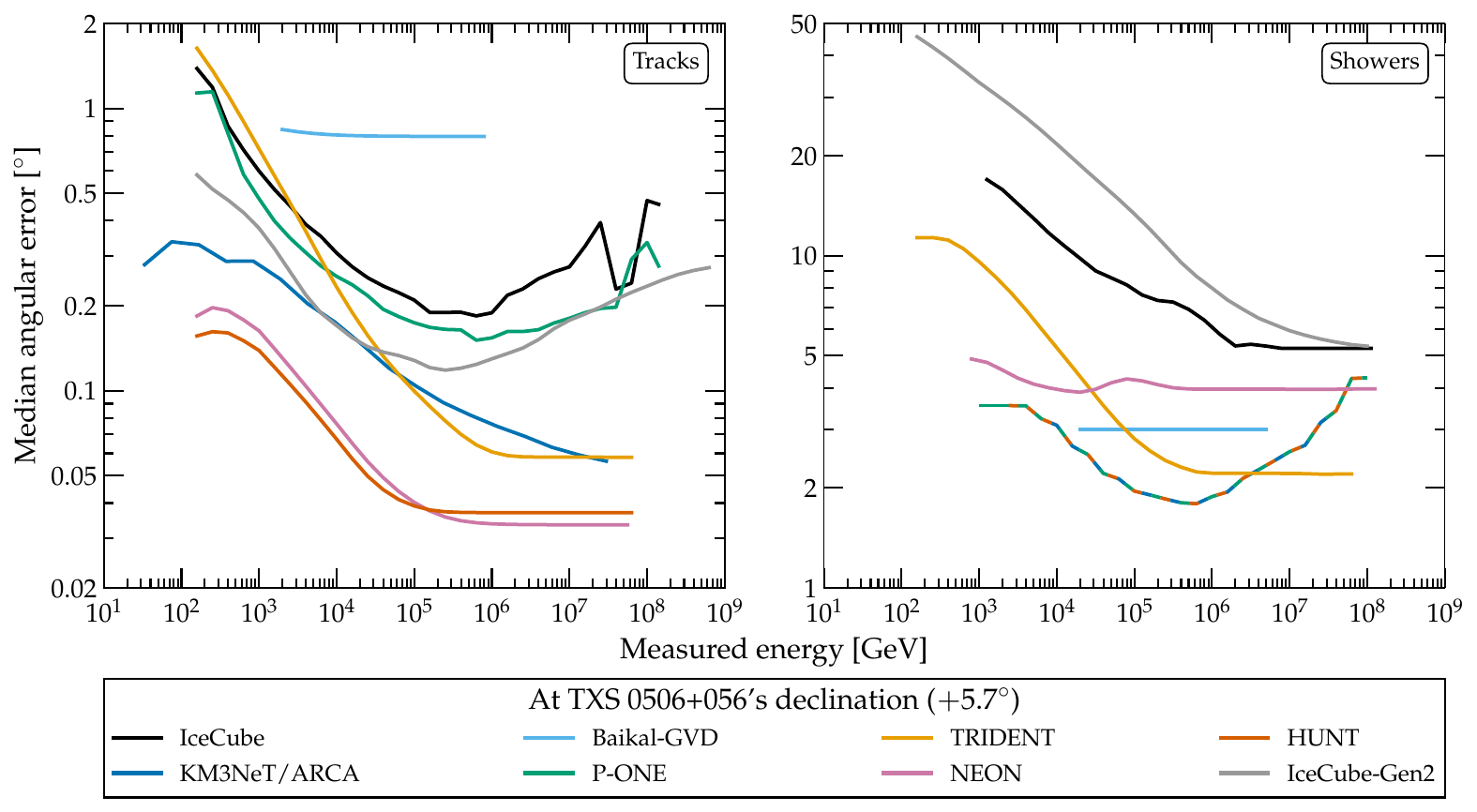}
  \caption{\label{fig:pointing}\textbf{\textit{Pointing of the eight telescopes.}}
  Median angle between a neutrino and its event, at the declination of TXS~0506+056, averaged over a day, inside the measured energies and angles that each sample analyzes.
  KM3NeT/ARCA, P-ONE, and HUNT share ARCA's shower pointing, so their shower curves coincide (drawn in alternating colors).
  The track pointing of IceCube and P-ONE scatters above 1~PeV, where the released tables of IceTracks-DR2, from which both are built, hold fewer than a thousand simulated events at this declination.
  Showers point several to a hundred times less precisely than tracks.
  See Appendix~\ref{app:telescopes} for each telescope.}
\end{figure*}
%%%%%%%%%%%%%%%%%%%%%%%%%%%%%%%%%%%%%%%%%%%%%%%%%%%%%%%%

This appendix describes how we turn IceCube's public data into the response of a telescope, $\mathcal{R}_{k\alpha i}$ in \equ{events}.
We build the responses as in Appendix~A of \Ref~\cite{Bustamante:2026knw}, which gives the procedure in full.
Here we give what differs from it or what it does not state.
The difference concerns IceCube's own showers, which there come from the cascades that IceCube used to observe the Galactic plane~\cite{IceCube:2023ame, IceCube:GalacticPlaneData}, without double cascades, and here from MESE, which also gives IceCube's double cascades.
Appendix~\ref{app:telescopes} describes, for each telescope, which of its collaboration's published results we use and how our response compares with the performance that the collaboration reports.
Appendix~\ref{app:systematics} describes the backgrounds, including the self-veto of atmospheric neutrinos and the atmospheric muons that survive the selections.
Here and in Appendices~\ref{app:telescopes} and~\ref{app:systematics}, an alternative is one of the 22 choices that we test, one at a time, in place of our main ones (Sec.~\ref{sec:results_robustness} and \figu{variants}).

\subsection{Tracks}

For each season of IceCube and each band of declination, IceTracks-DR2 gives the effective area that multiplies the summed flux of $\nu_\mu$ and $\bar\nu_\mu$, \ie, the average of their two areas~\cite{IceCube:2026ifi}.
For each neutrino energy, it also gives the joint probability of the measured energy and of the angle between the neutrino and the reconstructed track~\cite{IceCube:DR2Data}.
We use both as released, as in \Ref~\cite{Bustamante:2026knw}.
The release also estimates the angular error of each event, which a source search can use to weight it.
We average over it, as for the other telescopes, whose collaborations publish no such estimates.
Using it would raise the expected test statistic for discovering a source with IceCube alone by 13--19\%, but would shrink the uncertainty of the flavor measurement with all eight telescopes by less than 0.3\% while roughly doubling the computing time.
Above 1~PeV, the release's tables for the 2010--11 season and for the 2011--22 seasons disagree for up-going tracks, for reasons that it does not state.
Taking the energy dependence of the former changes our uncertainties by less than 1\%.

\subsection{Showers and double cascades}

The MESE release tabulates the effective areas of its three event types per flavor, interaction, and each of ten bands of direction, from 1~TeV to 10~PeV in neutrino energy~\cite{IceCube:MESEflavorData}.
They, too, include IceCube's selection and the crossing of Earth, separately for each channel.
As in \Ref~\cite{Bustamante:2026knw}, we divide them by $\ln 10$, the factor that makes them reproduce, to within 2\%, the astrophysical events of IceCube's spectral-break analysis~\cite{IceCube:2025tgp, IceCube:MESEbreakData}.
We read the energies that the release tabulates as the centers of its bins.
Reading them as the upper edges is an alternative.

\subsection{Deposited energy}

Because MESE's tables of measured energy mix all channels, we split them with the model of \Ref~\cite{Bustamante:2026knw}, which gives, for each channel, the distribution, $p_{\rm ch}(E_{\rm dep}|E)$, of the energy that it deposits, measured as the energy of the electromagnetic shower that would make the same light.
It draws the inelasticity, $y$, from the cross sections of \Ref~\cite{Cooper-Sarkar:2011jtt} and the light yield of hadronic showers from \Ref~\cite{IceCube:2013llx}.
In a $\nu_\tau$ CC interaction, the tau carries the energy $(1-y)E$.
The $\nu_\tau$ from its decay takes a share $z$ of it, distributed as~\cite{Dutta:2000jv}
\begin{equation}
  \frac{dn}{dz} = \sum_i B_i\,\left[g_{0,i}(z) + P\,g_{1,i}(z)\right] ,
  \label{equ:taudecay}
\end{equation}
where $B_i$ is the branching fraction of decay channel $i$~\cite{ParticleDataGroup:2024cfk}, $g_{0,i}$ and $g_{1,i}$ are given in Table~\ref{tab:taudecay}, and $P = -1$ is the polarization of the taus made in CC interactions.

For decays into $\rho$ and $a_1$, the denominator of $g_{1,i}$ is $(1-r_i)^2$, as for the pion and as the kinematics of a two-body decay requires; \Ref~\cite{Dutta:2000jv} prints $(1-r_i)$.
Of the tau's decay products, the hadrons make a shower, an electron deposits all of its energy, and a muon makes a track.
The electron's share of the tau's energy has the same distribution as that of the $\nu_\tau$, because the matrix element of the decay is symmetric in the two.
We fit MESE's selection, described below, to its areas for $\nu_e$ CC showers only.
With it, this model reproduces MESE's areas for NC and $\nu_\tau$ CC showers to within about 10\%, as it does the median measured energies of HESE's simulated showers in each channel (Appendix~\ref{app:icecube}).

\begin{table}[t]
  \caption{\label{tab:taudecay}\textbf{\textit{Energy distribution of the $\nu_\tau$ from tau decays.}}
  Terms of \equ{taudecay}, from \Ref~\cite{Dutta:2000jv}, with the denominator of $g_{1,i}$ for $\rho$ and $a_1$ corrected (see text).
  The branching fractions are those of \Ref~\cite{ParticleDataGroup:2024cfk}, with the two three-pion modes combined as $a_1$ and the remainder assigned to other hadrons.
  Here $z$ is the share of the tau's energy taken by the $\nu_\tau$, $\ell = e, \mu$, $r_i = (m_i/m_\tau)^2$ with $m_i$ the mass of the meson, $\Theta_i = \Theta(1-r_i-z)$ with $\Theta$ the step function, $\kappa_\pi = 1$, and $\kappa_i = (1-2r_i)/(1+2r_i)$ for $\rho$ and $a_1$.}
  \centering
  \begin{ruledtabular}
  \begin{tabular}{lcll}
    Channel & $B_i$ [\%] & $g_{0,i}(z)$ & $g_{1,i}(z)$ \\
    \hline\noalign{\vskip 2pt}
    $e + \bar\nu_e + \nu_\tau$ & 17.82 & \multirow{2}{*}{$\frac{5}{3} - 3z^2 + \frac{4}{3}z^3$} & \multirow{2}{*}{$\frac{1}{3} - 3z^2 + \frac{8}{3}z^3$} \\
    $\mu + \bar\nu_\mu + \nu_\tau$ & 17.39 & & \\[3pt]
    $\pi + \nu_\tau$ & 10.82 & \multirow{3}{*}{$\frac{\Theta_i}{1-r_i}$} & \multirow{3}{*}{$-\kappa_i\,\Theta_i\,\frac{2z-1+r_i}{(1-r_i)^2}$} \\
    $\rho + \nu_\tau$ & 25.49 & & \\
    $a_1 + \nu_\tau$ & 18.28 & & \\[3pt]
    Other hadrons & 10.20 & $\frac{\Theta(0.3-z)}{0.3}$ & 0 \\
  \end{tabular}
  \end{ruledtabular}
\end{table}

\subsection{Shower selections}

We describe a selection by the fraction of showers that it keeps at each deposited energy, $\epsilon(E_{\rm dep}) = [1+(E_{50}/E_{\rm dep})^{n}]^{-1}$, where $E_{50}$ is the energy at which it is half efficient and $n$ sets how steeply it rises.
As in \Ref~\cite{Bustamante:2026knw}, we fit both band by band in direction.
MESE sets its fiducial volume separately in each band of direction, most strictly for down-going events, since atmospheric muons come only from above~\cite{IceCube:2025ewu}.
As a result, its selection is half efficient at 10.3~TeV for showers from straight above and at 2.3~TeV for those from straight below (\mbox{$n = 2.0$--2.5} in every band).
For a telescope without published shower areas, each channel's area is MESE's, rescaled to the telescope's selection and volume with Eq.~(A2) of \Ref~\cite{Bustamante:2026knw}, so that each channel keeps the crossing of Earth, tau regeneration included, that IceCube's simulation gives it.

%%%%%%%%%%%%%%%%%%%%%%%%%%%%%%%%%%%%%%%%%%%%%%%%%%%%%%%%
\begin{table}[t]
  \caption{\label{tab:eres}\textbf{\textit{Energy resolution of showers.}}
  Relative width of the log-normal distribution of the measured energy around the deposited energy, at three deposited energies.
  The row of IceCube-Gen2 is for its new strings, which select showers from about 67~TeV.}
  \centering
  \begin{ruledtabular}
  \begin{tabular}{lccc}
    Telescope & 10~TeV & 100~TeV & 1~PeV \\
    \hline\noalign{\vskip 3pt}
    IceCube & 8.9\% & 8.3\% & 8.8\% \\
    KM3NeT/ARCA, P-ONE, HUNT & 9.8\% & 6.2\% & 5.5\% \\
    Baikal-GVD & 20\% & 20\% & 20\% \\
    TRIDENT & 9.2\% & 9.2\% & 9.2\% \\
    NEON & 29\% & 25\% & 25\% \\
    IceCube-Gen2 & 105\% & 40\% & 19\% \\
  \end{tabular}
  \end{ruledtabular}
\end{table}
%%%%%%%%%%%%%%%%%%%%%%%%%%%%%%%%%%%%%%%%%%%%%%%%%%%%%%%%

\subsection{Energy and angular resolution}

Table~\ref{tab:eres} lists the energy resolution of showers in each telescope, \ie, the relative width of the log-normal distribution with which we smear their deposited energy.
IceCube's energy resolution, that of its deep-learning cascade selection, is the 68th percentile of the relative error in the deposited energy of $\nu_e$ CC showers~\cite{IceCube:2023ame, IceCube:GalacticPlaneData}.
KM3NeT/ARCA has published its own~\cite{KM3NeT:2024paj}, which P-ONE and HUNT also take.
Baikal-GVD, TRIDENT, and NEON take their own (Appendix~\ref{app:telescopes}); the new strings of IceCube-Gen2 take that of its design report~\cite{IceCube-Gen2:TDR}.

Figures~\ref{fig:responses} and~\ref{fig:pointing} show the resulting effective areas and median angles of the eight telescopes, for tracks as well as for showers.
For showers, we draw the angle between the neutrino and the shower from a point spread at the deposited energy.
IceCube's point spread follows the 20th, 50th, and 80th percentiles of this angle released for its deep-learning cascade selection~\cite{IceCube:2023ame, IceCube:GalacticPlaneData}.
These percentiles leave out the systematic uncertainties of the detector, which IceCube estimates would widen them by about 5\% at 1~TeV, rising to 30\% at 1~PeV~\cite{IceCube:2023ame}.
We widen them accordingly, as in \Ref~\cite{Bustamante:2026knw}.
KM3NeT/ARCA has released its own~\cite{KM3NeT:ARCAirfData}, which P-ONE and HUNT also take.
Baikal-GVD, TRIDENT, and NEON take their own point spreads (Appendix~\ref{app:telescopes}); the new strings of IceCube-Gen2 take that of its design report~\cite{IceCube-Gen2:TDR}, widened as IceCube's.
For IceCube's own showers above 50~TeV, the angular resolution of its improved likelihood reconstruction~\cite{IceCube:2024csv} is an alternative.

\subsection{From the South Pole to another site}

As in \Ref~\cite{Bustamante:2026knw}, we follow a source across the local sky of each telescope in 720 steps of two minutes.
At each, we read every response at the local zenith angle, linearly in its cosine between the centers of the response's bins, and count events only while a sample accepts the source's direction, \eg, for tracks, while the zenith angle exceeds $85^\circ$.
We integrate the backgrounds, which depend on the direction in the local sky, over rings of angular distance around the source at every step.

%%%%%%%%%%%%%%%%%%%%%%%%%%%%%%%%%%%%%%%%%%%%%%%%%%%%%%%%
%%%%%%%%%%%%%%%%%%%%%%%%%%%%%%%%%%%%%%%%%%%%%%%%%%%%%%%%
\section{The eight telescopes}
\label{app:telescopes}

Except for IceCube's showers and double cascades, the responses of the telescopes are those of \Ref~\cite{Bustamante:2026knw}, whose Appendix~A builds them and whose Table~A.2 compares them with the collaborations' published results, each comparison emulating the collaboration's analysis with a pass mark fixed before computing.
For each telescope, this appendix summarizes that construction and adds what this paper needs beyond it: details that \Ref~\cite{Bustamante:2026knw} omits, the alternatives of \figu{variants}, and the comparisons.

%%%%%%%%%%%%%%%%%%%%%%%%%%%%%%%%%%%%%%%%%%%%%%%%%%%%%%%%
\begin{figure*}[t]
  \centering
  \includegraphics[width=\textwidth]{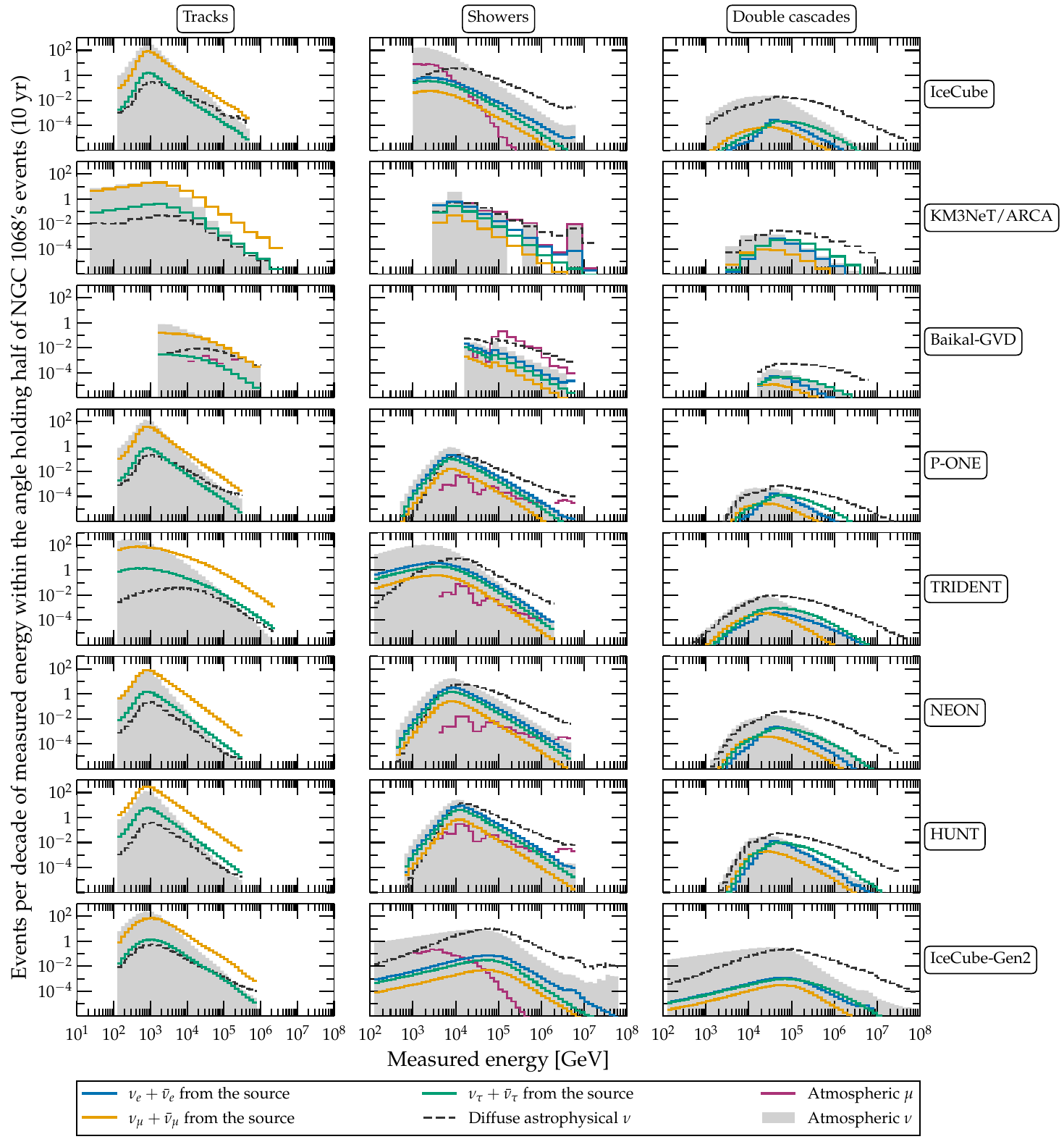}
  \caption{\label{fig:energy_ngc1068}\textbf{\textit{Events around NGC~1068 against measured energy.}}
  For a true pion-decay composition.
  These are the inputs of the fit, at the nominal values of the nuisance parameters.
  The public repository holds the same for the other sources and against the angle from the source.
  The background outnumbers the source's showers in every telescope, by factors from about three in HUNT and P-ONE to more than a hundred in IceCube and IceCube-Gen2.
  See Sec.~\ref{sec:detection_bkg} for details.}
\end{figure*}
%%%%%%%%%%%%%%%%%%%%%%%%%%%%%%%%%%%%%%%%%%%%%%%%%%%%%%%%

Figure~\ref{fig:energy_ngc1068} shows what these responses yield for NGC~1068 in ten years: for each telescope and event type, the events from the source, per flavor, and from the backgrounds, against measured energy and inside the angle that holds half of the source's events.
Inside that angle, the eight telescopes together would detect about 450 tracks from the source against about 780 from the backgrounds, but only about 20 showers against about 340, and almost no double cascades.
The source's tracks number more than half of their background, but its showers, which carry the information on $\nu_e$ and $\nu_\tau$, are outnumbered about 17 to 1.
For the 2014--15 flare, whose 158 days hold little background, the same telescopes would detect about 22 showers against 13 from the backgrounds, which is why its composition is measured more precisely (Sec.~\ref{sec:results_flare}).
The public repository holds its version of the figure~\cite{NuSourceFlavorRepo}.

\subsection{IceCube}
\label{app:icecube}

Our main response of IceCube joins MESE's showers and double cascades to the tracks of IceTracks-DR2; \Ref~\cite{Bustamante:2026knw} joins the cascades that IceCube used to observe the Galactic plane to the same tracks instead.
We leave out MESE's own tracks, because 37\% of them are also in IceCube's sample of through-going tracks~\cite{IceCube:2025ewu} and the public data do not tell which.
MESE's cascades and DR2's tracks, instead, overlap little: when IceCube combined similar samples, only 0.5\% of its cascades were also among its tracks~\cite{IceCube:2025ewu}, so we keep both whole.
Removing MESE's $\nu_\mu$ CC cascades and the 17.4\% of its $\nu_\tau$ CC cascades whose taus decay into muons, an upper bound on the overlap, is an alternative.
Three other versions of IceCube's response, built from MESE alone or from HESE, serve as cross-checks: with each, IceCube alone also leaves the composition unconstrained~\cite{NuSourceFlavorRepo}.

We test this response in four ways.
To test the tracks, we compute DR2's $5\sigma$ discovery fluxes as IceCube does.
They agree with IceCube's~\cite{IceCube:2026ifi} to within 11\% at declinations from $0^\circ$ to $64^\circ$.
To test MESE's areas and their division by $\ln 10$, we predict the astrophysical events that MESE released at the best fit of its flavor analysis.
The ratios between its event types agree to within 2\%, but MESE's events of every type are about 13\% fewer than ours.
The release leaves this common offset unexplained.
We take it as the prior uncertainty of MESE's normalization (Appendix~\ref{app:systematics}).
To test the energy that each channel deposits, we reproduce the median measured energy of each channel in HESE's simulation above 60~TeV to within 10\%.
To test how we move IceCube's response to other sites, we reproduce the forecasts for NGC~1068 of PLE$\nu$M, a proposed global network of IceCube-like telescopes at five sites~\cite{Schumacher:2025qca}.
Our uncertainties on the flux normalization and spectral index of NGC~1068 agree with PLE$\nu$M's (built using DR1) to within 20\%, except the uncertainty on the normalization for PLE$\nu$M's largest network, which is 27\% larger.
The reason is that we read DR2's pointing at each site's own zenith angles, where up-going tracks point less precisely than horizontal ones, whereas PLE$\nu$M gives all of its telescopes one pointing.
With DR2's pointing for horizontal tracks at every site, all our uncertainties agree with PLE$\nu$M's to within 20\%.

\subsection{KM3NeT/ARCA}
\label{app:arca}

As in \Ref~\cite{Bustamante:2026knw}, KM3NeT/ARCA uses its released response for 230 strings~\cite{KM3NeT:ARCAirfData}, its all-sky areas per channel for $\nu_\tau$ CC and NC showers and for the Glashow resonance~\cite{KM3NeT:2024paj, Glashow:1960zz}, and IceCube-like $\nu_\mu$ CC showers and double cascades with ARCA's selection.
Its areas include absorption in Earth but not tau regeneration~\cite{KM3NeT:2024paj}.
We take the Glashow resonance for down-going neutrinos only and remove from the showers those that become double cascades.
The response reproduces ARCA's $5\sigma$ discovery fluxes for four spectral indices, three live times, and nine declinations~\cite{KM3NeT:2024paj}, emulating ARCA's own joint analysis of its tracks and showers.

\subsection{Baikal-GVD}
\label{app:gvd}

As in \Ref~\cite{Bustamante:2026knw}, Baikal-GVD's showers take its published areas per flavor~\cite{Baikal-GVD:2020irv, Avrorin:2022lyk}, normalized to its published samples: by 0.63 below 70~TeV~\cite{GVD:2025lya} and by a factor that rises from 0.65 at 100~TeV to 0.97 at 3~PeV above~\cite{Baikal-GVD:2022fis, Baikal-GVD:2021civ}.
Their median pointing is $3^\circ$ and their energy precision 20\%.
Above the horizon, where GVD publishes only all-sky areas, we take each flavor's shower area as uniform in direction.
We scale the telescope to 20 clusters (our assumption for its completed size).
Its tracks multiply DR2's area by the projected area of one of its clusters~\cite{Baikal-GVD:2022fmn} and by a selection in the energy of the entering muon, fitted to GVD's published track sample, and take that sample's pointing~\cite{Safronov:2025dbo}.
Its double cascades, IceCube-like, are cleaner than GVD's own: for every identified $\nu_\tau$, GVD's selection admits about ten times more misidentified $\nu_e$ and four times more misidentified $\nu_\mu$ than ours~\cite{Baikal-GVD:2023skt, Baikal-GVD:2023srj}.
GVD's efficiency for $\nu_\tau$ double cascades is reproduced, but its shower areas above 3.5~PeV~\cite{Baikal-GVD:2025kbe} are reproduced only in part, because they come from a looser selection than ours.

\subsection{P-ONE}
\label{app:pone}

As in \Ref~\cite{Bustamante:2026knw}, P-ONE's tracks are DR2's, with the area and the angular errors multiplied by the ratios of its published area for up-going tracks at trigger level and of its median angular error to IceCube's~\cite{Twagirayezu:2023cpv, Karle:2010xx}.
Its showers take ARCA's selection, energy precision, and pointing, scaled to 0.37~km$^3$: its 70 strings, each with its share of their 80-m triangular grid, times the 950-m span of their optical modules~\cite{Twagirayezu:2023cpv} (our definition).
P-ONE stands at the site of its pathfinder, STRAW~\cite{STRAW:2018osc}.
Its published pointing comes from a reconstruction started at the true direction.
Its current reconstruction is 2.4 times coarser at 10~TeV and 1.3 times at 100~TeV~\cite{Henningsen:2023slc}.
The volume inside its clusters, 0.19~km$^3$, and that of the whole array, 0.66~km$^3$, are alternatives, as are a track area half as large and, for its showers, the pointing of TRIDENT or of IceCube instead of ARCA's.
No published performance of P-ONE can yet test our response.

\subsection{TRIDENT}
\label{app:trident}

As in \Ref~\cite{Bustamante:2026knw}, TRIDENT's tracks and showers take the effective areas and angular errors that it has published for a 1000-string design~\cite{Morton-Blake:2025vpp}, scaled to the 1211 strings of its baseline design~\cite{TRIDENT:2022hql}, with the energy precision of \Ref~\cite{Wang:2026kka} and the fractions of $\nu_\tau$ CC showers identified as double cascades of \Ref~\cite{Tian:2025ymh}.
We read its areas as the average of $\nu$ and $\bar\nu$, as every release that states its convention does.
Their sum is an alternative.
Its pointing follows the medians and 68\% ranges of its angular errors.
ARCA's point-spread shape stretched to those medians is an alternative, as are the track area and pointing of its first proposal~\cite{TRIDENT:2022hql}.
The response reproduces the $5\sigma$ discovery time of NGC~1068 and the ten-year discovery flux for an $E^{-2}$ spectrum of \Ref~\cite{TRIDENT:2022hql}, but not that for $E^{-3}$, which the same emulation reproduces with the response of TRIDENT's 2023 proceedings~\cite{Chang:2023aae}, the one that TRIDENT likely used for it.

\subsection{NEON}
\label{app:neon}

As in \Ref~\cite{Bustamante:2026knw}, NEON's tracks take its published effective area~\cite{Zhang:2024slv}, ARCA's point-spread shape stretched to its median angular error, and IceCube's measured energies, while its showers take ARCA's selection over 6.8~km$^3$, with the pointing and energy precision of NEON's reconstruction of showers~\cite{Lin:2026zrg}.
NEON publishes its track area in five bands of direction, in two panels a factor of two apart~\cite{Zhang:2024slv}.
We use the upper one, read as the average of $\nu$ and $\bar\nu$, smoothed in energy between about 1~TeV and 1~PeV, and continued outside with DR2's energy dependence: it reproduces NEON's ten-year $5\sigma$ discovery fluxes below the horizon, which the lower one, an alternative, misses by about a third.
Its site, $17.4^\circ$\,N, and its depth, 3.5~km, are our assumptions.

\subsection{HUNT}
\label{app:hunt}

As in \Ref~\cite{Bustamante:2026knw}, HUNT's tracks take its published all-sky effective area and median angular error for a candidate layout of nine clusters~\cite{Huang:2025auf}, with the dependence on direction of the clusters' projected area (our assumption).
Its showers take ARCA's selection, with its turn-on never below 10~TeV, and ARCA's energy precision and pointing, scaled to 34~km$^3$.
We read the area as the average of $\nu$ and $\bar\nu$, which HUNT's published event rates confirm, and continue it with DR2's energy dependence below 1~TeV, where it is not published, and above 30~TeV, where HUNT does not say how it treats the crossing of Earth.
Its tracks take ARCA's point-spread shape stretched to HUNT's median, and IceCube's measured energies.
DR2's dependence on direction, instead of the projected area's, is an alternative, as are, for its showers, the pointing of TRIDENT or of IceCube instead of ARCA's.
Its site and depth are our assumptions (Table~\ref{tab:telescopes}).
The response reproduces HUNT's discovery potential for NGC~1068~\cite{Huang:2025auf} when we measure muon energies with the precision of 0.3 in $\log_{10}E$ that HUNT assumes.
With IceCube's measured energies, which we keep, our discovery fluxes are 5--20\% higher but still pass.

\subsection{IceCube-Gen2}
\label{app:gen2}

As in \Ref~\cite{Bustamante:2026knw}, IceCube-Gen2 follows its technical design report~\cite{IceCube-Gen2:TDR} and the public code and tables behind its projections~\cite{toise, photospline, Whitehorn:2013nh}.
Its tracks are DR2's, with the area multiplied by the gain of IceCube-Gen2 over IceCube that the report's own models give, never below one.
We apply the gain, instead of using the report's area of IceCube-Gen2 directly, because the report's model of IceCube falls 1.4--3.5 times below DR2.
Its new strings add showers and double cascades from 4.9~km$^3$ outside IceCube, scaled from MESE with the report's selection, which turns on at about 67~TeV.

IceCube's pointing and energy precision of tracks are scaled by the ratio of IceCube-Gen2's to IceCube's in the report's models.
IceCube's own starting events are kept.
Adding the report's increment to DR2 is an alternative, as are a selection of the new strings that becomes half efficient at 200~TeV, where the report places their full efficiency, and the sharper track pointing behind the report's projections.
The report's significance for NGC~1068, relative to IceCube's, is reproduced.

The areas of the new strings for $\nu_e$ showers agree with the report's to within 11\% at 0.1--3~PeV, but those for $\nu_\mu$ and $\nu_\tau$ showers differ by up to 45\%.
Unlike our model, the report's code counts all the energy of hadrons as visible and leaves out the hadronic shower of $\nu_\tau$ CC interactions.
With these two rules, our $\nu_\mu$ and $\nu_\tau$ areas agree with the report's to within 25\%.

%%%%%%%%%%%%%%%%%%%%%%%%%%%%%%%%%%%%%%%%%%%%%%%%%%%%%%%%

%%%%%%%%%%%%%%%%%%%%%%%%%%%%%%%%%%%%%%%%%%%%%%%%%%%%%%%%
%%%%%%%%%%%%%%%%%%%%%%%%%%%%%%%%%%%%%%%%%%%%%%%%%%%%%%%%
\section{Backgrounds, systematic uncertainties}
\label{app:systematics}

This appendix describes how we compute the backgrounds of Sec.~\ref{sec:detection_bkg}, shown around NGC~1068 in \figu{energy_ngc1068}, and where the priors of the systematic uncertainties in our fits come from.

\subsection{Atmospheric neutrinos}

As in \Ref~\cite{Bustamante:2026knw}, we calculate, at 14 zenith angles, the fluxes of conventional and prompt $\nu_e$, $\nu_\mu$, and their antineutrinos, with the models of Sec.~\ref{sec:detection_bkg}.
Since the fluxes of neutrinos and antineutrinos differ, each passes through its own response.
The uncertainties of these fluxes come from the production of pions and kaons in air showers~\cite{Barr:2006it}, from the spectral index of cosmic rays, and from their composition, which we vary between the H4a and GST4 models~\cite{Gaisser:2013bla}, all as in IceCube's analysis~\cite{IceCube:2025ewu}.
Using SIBYLL-2.3c instead of SIBYLL-2.3d would change the fluxes by at most 2.5\% at 1~TeV--1~PeV.

\subsection{Self-veto}

An atmospheric neutrino from above that starts an event inside IceCube is often accompanied by muons from its own air shower, which can make MESE's selection reject the event~\cite{Schonert:2008is, Gaisser:2014bja}.
We compute the fraction of these neutrinos that passes the selection with nuVeto~\cite{Arguelles:2018awr}, as IceCube does.
The calculation needs the probability that a muon reaching the detector with a given energy causes the rejection.
MESE publishes this probability for one band of direction and one layer of depth~\cite{IceCube:2025ewu}.
We use it in all five bands and three layers of MESE's calculation~\cite{Basu:2025thesis}, each layer evaluated a third of the way into it (our choices).
IceCube's published passing fractions~\cite{IceCube:2025ewu} are reproduced to within 5\% at 1--10~TeV only if muons that stop before reaching the detector can also cause the rejection, with the probability that MESE's formula gives below 1~GeV.
We follow IceCube in this.
Letting only the muons that reach the detector cause the rejection is an alternative.
Only IceCube's starting events need the self-veto: the other telescopes keep showers only from near or below the horizon, or use published backgrounds.

\subsection{Published backgrounds}

For IceCube's MESE cascades, we take the conventional atmospheric background from MESE's release, for the best fit of its flavor analysis~\cite{IceCube:MESEflavorData}.
The release gives it against measured energy and zenith angle separately.
We join the two into one distribution by rescaling ours until it matches both.
The released background includes the effect of MESE's cuts on the measured direction, which our effective areas, given in true direction, cannot reproduce.
Just above the horizon, it holds 1.6 times our cascades.
Our own calculation in place of the release's is an alternative.
For IceCube's double cascades, whose released background shows no self-veto, we use our calculation.

We use KM3NeT/ARCA's published backgrounds as released, except that we scale its track background to our cut on the local zenith angle, by the ratio that our calculation gives.
We split its shower background into neutrinos and muons with its published muons.
We join Baikal-GVD's published backgrounds into one distribution in energy and direction, as we do MESE's.
Everywhere else, we use our own calculation, which also gives how every background, published or not, changes with the systematic uncertainties.

\subsection{Atmospheric muons}

For IceCube, the atmospheric muons that survive the selection come from MESE's released template.
As in \Ref~\cite{Bustamante:2026knw}, P-ONE, TRIDENT, NEON, and HUNT take the muons that KM3NeT/ARCA has published~\cite{KM3NeT:2024paj}, multiplied by the ratios of their volumes and of the muon intensities at their depths to ARCA's~\cite{Bugaev:1998bi}.
The new strings of IceCube-Gen2 take MESE's template, scaled in the same way and weighted at each energy by the ratio of their selection to MESE's, which leaves few muons below their 67~TeV threshold.
Since the muons of these five telescopes are scaled from those of other telescopes, two alternatives multiply them by three and by one third.
When we lower the shower thresholds, we multiply the muons at each energy by the ratio of the lowered selection of horizontal showers to the published one.

\subsection{Diffuse astrophysical flux}

The diffuse flux from all other sources follows the broken power law of IceCube's 2026 combined fit~\cite{IceCube:2025ewu}, with the uncertainties of the fit as priors.
Its flavor composition is that of sources that make no $\nu_\tau$, with their $\nu_e$ fraction free (Sec.~\ref{sec:statistics}); \Ref~\cite{Bustamante:2026knw} leaves its composition at Earth free instead.

\subsection{Priors}

The priors of the atmospheric fluxes, of the diffuse flux, and of each telescope are those of Table~C.1 of \Ref~\cite{Bustamante:2026knw}, with two changes for IceCube.
First, our MESE-based response of IceCube replaces the two parameters of IceCube's Galactic-plane cascades in \Ref~\cite{Bustamante:2026knw}, their normalization and the share of $\nu_\mu$ kept as showers, with the normalization of MESE's areas.
Its prior of 13\% is the common offset of MESE's released events (Appendix~\ref{app:icecube}).
Second, the HESE-based versions of IceCube, which serve only as cross-checks, add HESE's energy scale, $0.99 \pm 0.1$, its atmospheric muons, $\pm50\%$, and the difference between its azimuthal and zenith errors, uniform between $0.3^\circ$ and $0.6^\circ$~\cite{IceCube:2020wum}.

\FloatBarrier

%%%%%%%%%%%%%%%%%%%%%%%%%%%%%%%%%%%%%%%%%%%%%%%%%%%%%%%%
%%%%%%%%%%%%%%%%%%%%%%%%%%%%%%%%%%%%%%%%%%%%%%%%%%%%%%%%
\section{Statistical details}
\label{app:statistics}

%%%%%%%%%%%%%%%%%%%%%%%%%%%%%%%%%%%%%%%%%%%%%%%%%%%%%%%%
\begin{figure*}[t]
  \centering
  \renewcommand{\thefigure}{E.\arabic{figure}}%
  \includegraphics[width=\textwidth]{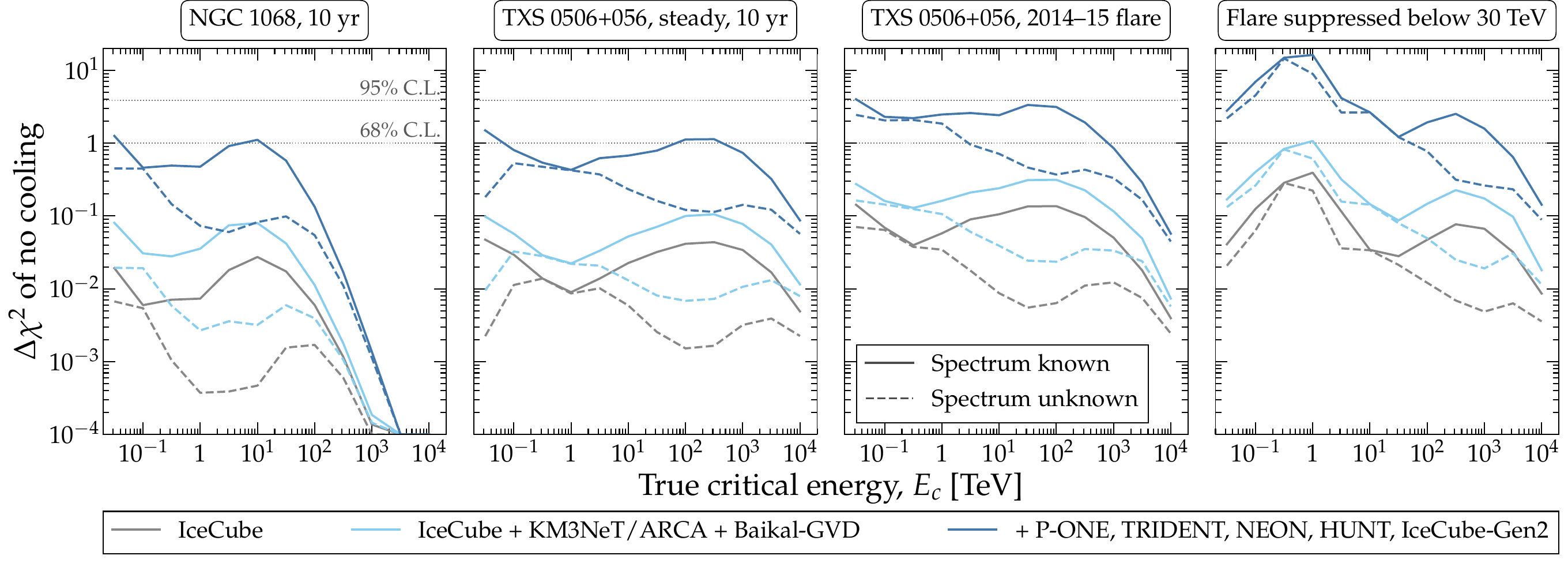}
  \caption{\label{fig:cooling}\textbf{\textit{How strongly no cooling is excluded.}}
  The $\Delta\chi^2$ of the best fit without cooling, \ie, with a constant pion-decay composition, to a source cooled at each true critical energy, with every systematic uncertainty.
  An unknown spectrum is free to bend [\equ{bent}].
  The 68\% and 95\%~C.L.\ levels are for one parameter.
  With all eight telescopes, the flare suppressed below 30~TeV excludes a source without cooling at 95\%~C.L.\ for $E_c$ between about 0.1 and 3~TeV, \ie, fields between about $6\times10^5$ and $2\times10^7$~G, or only up to 1~TeV with its spectrum unknown.
  Of the other sources, only the 2014--15 flare does so, at the strongest field, $6\times10^7$~G, and only with its spectrum known.
  See Sec.~\ref{sec:statistics_bfield} for details.}
\end{figure*}
%%%%%%%%%%%%%%%%%%%%%%%%%%%%%%%%%%%%%%%%%%%%%%%%%%%%%%%%

This appendix gives the details of the fits of Sec.~\ref{sec:statistics}: the free parameters of the source, how we scan the flavor triangle, how the population of flares enters, how we fit cooled sources, and the approximations of the method.

\subsection{Free parameters}

Besides the flavor composition and the nuisance parameters, each fit leaves free the normalization of the source, within three orders of magnitude of its true value (six for cooled sources), and its spectral index, between 1 and 5.
The index reaches its lower bound in two cases only: at a few points inside the 95\% region of IceCube alone but outside its 68\% region, and at many points, some inside the 68\% region, when the existing telescopes fit NGC~1068's spectrum with a cutoff.
The fits at the benchmark compositions never reach it, so the tests of the benchmarks are not affected.

\subsection{Scanning the flavor triangle}

We compute $\Delta\chi^2$ on a grid of step 0.02 in the flavor fractions and, for the source's $\nu_e$ fraction, in steps of 0.02 along the line of \equ{line}.
We fit the benchmark compositions directly, not through the grid, and find the lowest $\Delta\chi^2$ on the edge of no $\nu_\tau$ at Earth by moving along it.
Making a flare brighter, or shorter at the same fluence, never weakens our tests, except that of a composition with no $\nu_\tau$ at Earth for the flare ten times brighter and suppressed below 30~TeV.
That test is about 2\% stronger over 158 days than over 10 or 1~days, because the larger background of the longer flare constrains the energy scales and the misidentification of event types.

\subsection{The population of flares}

We divide the population of flares of Sec.~\ref{sec:sources} into eight bins of fluence, whose lower edges run from 0.01 to 30 times the fluence of the 2014--15 flare in steps of about half a decade; the last bin is open above.
Each bin enters the joint fit [\equ{stack}] as one 158-day flare at the fluence of its lower edge, with its exposure multiplied by the number of flares that the bin is expected to hold in ten years.
Taking the lower edge underestimates the events of each bin, so our results for the population are conservative.

\subsection{Cooled sources}

We normalize each cooled source so that IceCube detects as many tracks from it as from the same source without cooling.
We compute $\Delta\chi^2(E_c)$ [\equ{dchi2ec}] on a grid of step 0.125 in $\log_{10}(E_c/{\rm GeV})$, from half a decade below the lowest true $E_c$ that we study up to $10^8$~GeV.
A source measures the field at a given C.L.\ when the range of $\hat{B}$ is bounded on both sides, \ie, when that range lies inside this grid, which requires excluding a source without cooling at that C.L.
A bend of the intrinsic spectrum [\equ{bent}] can mimic the steepening of all flavors that the cooling of pions causes, but not the change of flavor that the cooling of muons causes (Appendix~\ref{app:cooling}).

\subsection{Approximations}

Asimov data give the median outcome of each measurement, not its spread from one experiment to another.
The confidence levels of our regions rest on Wilks' theorem, which holds only approximately near the edges of the triangle (Sec.~\ref{sec:statistics_earth}).
We have not tested their coverage with pseudo-experiments, which would take thousands of fits for every point of every scan.

%%%%%%%%%%%%%%%%%%%%%%%%%%%%%%%%%%%%%%%%%%%%%%%%%%%%%%%%
%%%%%%%%%%%%%%%%%%%%%%%%%%%%%%%%%%%%%%%%%%%%%%%%%%%%%%%%

%%%%%%%%%%%%%%%%%%%%%%%%%%%%%%%%%%%%%%%%%%%%%%%%%%%%%%%%
%%%%%%%%%%%%%%%%%%%%%%%%%%%%%%%%%%%%%%%%%%%%%%%%%%%%%%%%
\section{Synchrotron cooling, magnetic field}
\label{app:cooling}

%%%%%%%%%%%%%%%%%%%%%%%%%%%%%%%%%%%%%%%%%%%%%%%%%%%%%%%%
\begin{figure*}[t]
  \centering
  \renewcommand{\thefigure}{F.\arabic{figure}}%
  \includegraphics[width=\textwidth]{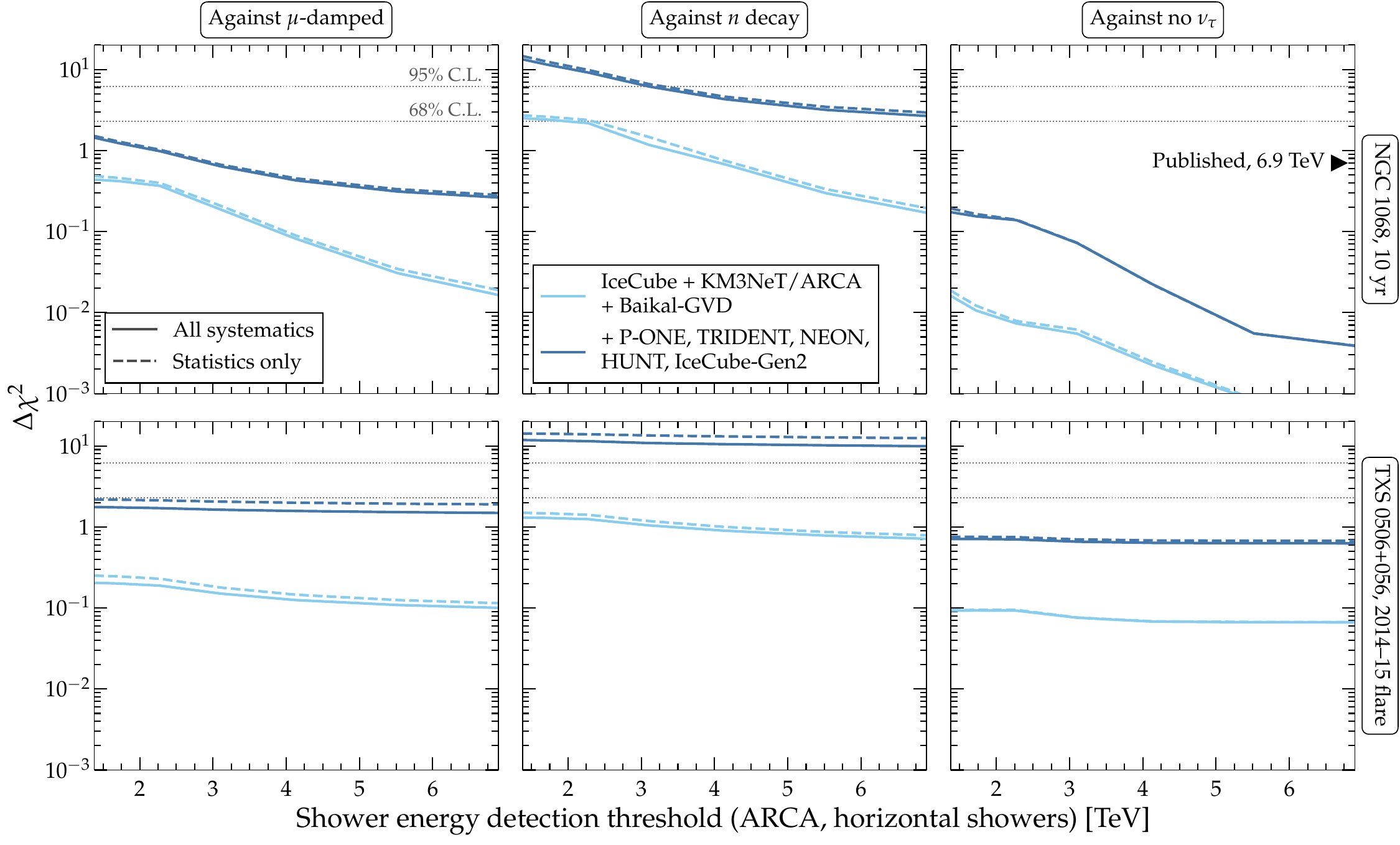}
  \caption{\label{fig:threshold_dchi2}\textbf{\textit{$\Delta\chi^2$ against the shower threshold.}}
  For a true pion-decay composition.
  ``Against'' a composition refers to its $\Delta\chi^2$ [\equ{dchi2}], which measures how strongly the telescopes rule it out; for no $\nu_\tau$ at Earth, it is the lowest $\Delta\chi^2$ on that edge of the flavor triangle.
  Every water telescope's threshold falls by the same factor as KM3NeT/ARCA's, except HUNT's, kept at 10~TeV.
  The 68\% and 95\%~C.L.\ levels are for two parameters.
  Lower thresholds help NGC~1068, with its steep spectrum, but hardly the flare, with its harder one.
  See Sec.~\ref{sec:results_threshold} for details.}
\end{figure*}

%%%%%%%%%%%%%%%%%%%%%%%%%%%%%%%%%%%%%%%%%%%%%%%%%%%%%%%%
\begin{figure*}[t]
  \centering
  \renewcommand{\thefigure}{F.\arabic{figure}}%
  \includegraphics[width=\textwidth]{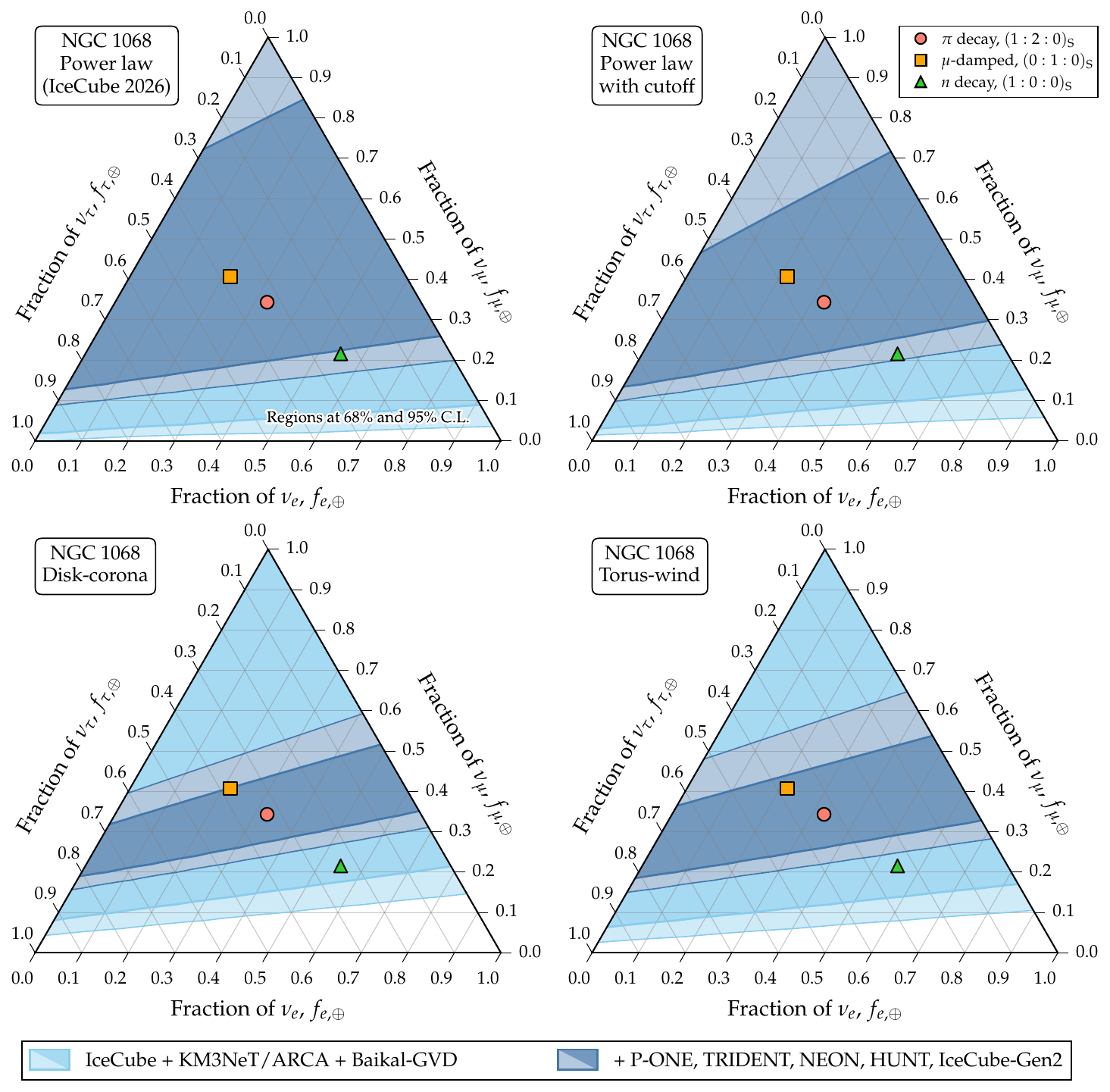}
  \caption{\label{fig:model_spectra}\textbf{\textit{Flavor composition of NGC~1068 for four spectra.}}
  For a true pion-decay composition, every systematic uncertainty, 10 years of data from each telescope, and the published shower selections.
  Each spectrum is fitted with its own shape.
  The flavor composition is measured best for the disk-corona and torus-wind models, which put more neutrinos at tens of TeV than the two power laws.
  See Sec.~\ref{sec:sources} for details.}
\end{figure*}

%%%%%%%%%%%%%%%%%%%%%%%%%%%%%%%%%%%%%%%%%%%%%%%%%%%%%%%%
\begin{figure*}[t]
  \centering
  \renewcommand{\thefigure}{F.\arabic{figure}}%
  \includegraphics[width=\textwidth]{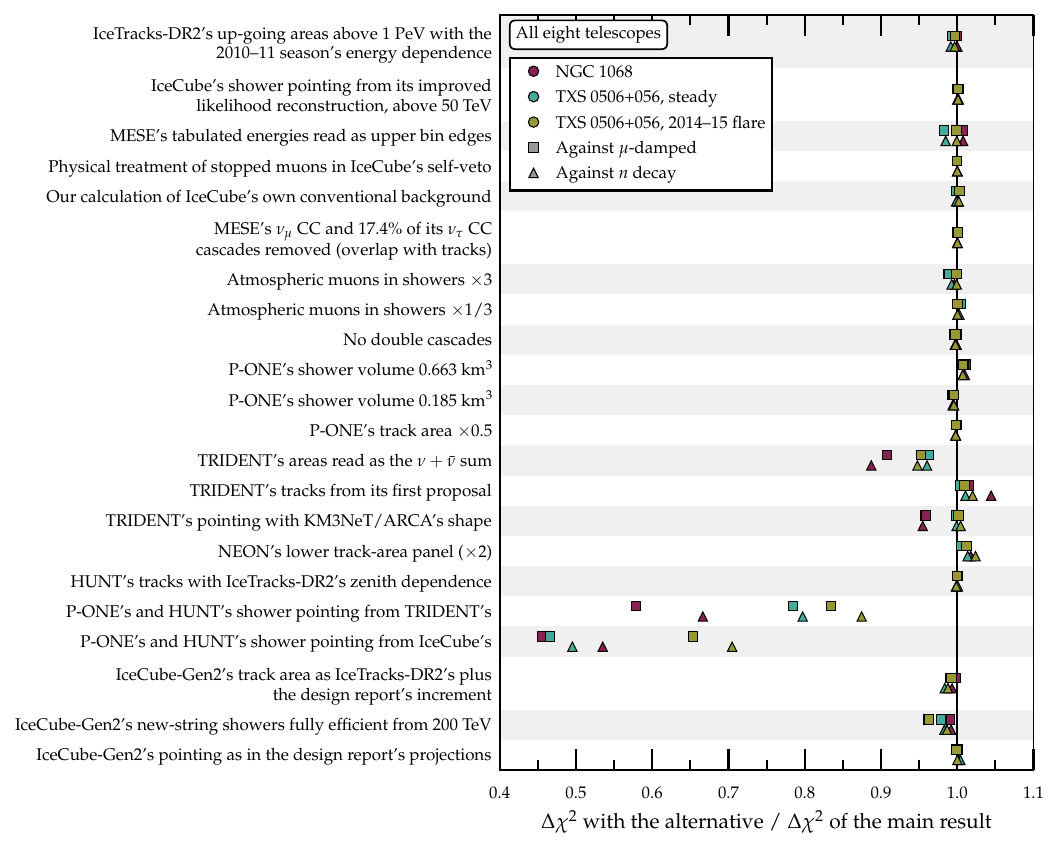}
  \caption{\label{fig:variants}\textbf{\textit{How each modeling choice moves the results.}}
  For a true pion-decay composition and every systematic uncertainty.
  ``Against'' a composition refers to its $\Delta\chi^2$ [\equ{dchi2}], which measures how strongly the telescopes rule it out.
  The uncertainty of the flavor measurement changes roughly as the inverse square root of the plotted ratio.
  The results move most when the showers of P-ONE and HUNT take a wider pointing.
  Appendices~\ref{app:responses}--\ref{app:systematics} describe each choice.}
\end{figure*}
%%%%%%%%%%%%%%%%%%%%%%%%%%%%%%%%%%%%%%%%%%%%%%%%%%%%%%%%

This appendix describes how we model synchrotron cooling to obtain $\mathcal{F}_\alpha$ in \equ{bent}, following \Refs~\cite{Kashti:2005qa, Lipari:2007su, Hummer:2010ai}.

%%%%%%%%%%%%%%%%%%%%%%%%%%%%%%%%%%%%%%%%%%%%%%%%%%%%%%%%
\subsection{Cooling and decay}

Particles of each species (pions, kaons, or muons) are injected with a spectrum $Q(\epsilon)$, where $\epsilon$ is the energy of the particle.
They lose energy at a rate proportional to $\epsilon^2$, while their decay rate falls as $1/\epsilon$ because of time dilation, so that in steady state the number of decays per unit energy is
\begin{equation}
  \label{equ:cooled}
  R(\epsilon)=\frac{\epsilon_c^2}{\epsilon^3}\int_\epsilon^\infty
  \exp\!\left[-\frac{\epsilon_c^2}{2}\left(\frac{1}{\epsilon^2}-\frac{1}{\epsilon'^2}\right)\right]Q(\epsilon')\,d\epsilon' ,
\end{equation}
where $\epsilon_c$ is the critical energy of the species, at which the two rates are equal: $E_{c,\mu}$ of \equ{ecrit} for muons, 18 and 630 times higher for pions and kaons.
Far below $\epsilon_c$, $R = Q$; far above it, for $Q \propto \epsilon^{-\gamma}$, $R \simeq (\epsilon_c/\epsilon)^2 Q/(\gamma-1)$, steeper by two powers of the energy.
Since every particle eventually decays, those that cool pile up just below $\epsilon_c$, raising the neutrino flux there by 19\% for an $E^{-2}$ spectrum but barely for the softer spectrum of NGC~1068.

%%%%%%%%%%%%%%%%%%%%%%%%%%%%%%%%%%%%%%%%%%%%%%%%%%%%%%%%
\subsection{Decay chains}

Pions decay as $\pi \to \mu + \nu_\mu$, as do kaons in 63.6\% of their decays~\cite{ParticleDataGroup:2024cfk}.
We leave out the other decays of kaons.
We assume that the source injects 0.1 kaons per pion of the same energy, close to the 0.13 charged kaons per charged pion that ALICE measures at mid-rapidity in proton-proton collisions at $\sqrt{s} = 7$~TeV~\cite{ALICE:2015ial}.
The muons take the rest of their parent's energy, so that their $Q$ follows from the $R$ of the pions and kaons, and decay as $\mu \to e + \nu_e + \nu_\mu$.
Each neutrino takes the mean share of energy of its decay: 0.213 of the pion's energy and 0.477 of the kaon's for their $\nu_\mu$, and a third of the muon's for each neutrino of muon decay.
We choose the parents' $Q$ so that, without cooling, it gives the source's neutrino spectrum and $(1:2:0)_{\rm S}$ at every energy.

%%%%%%%%%%%%%%%%%%%%%%%%%%%%%%%%%%%%%%%%%%%%%%%%%%%%%%%%
\subsection{The cooled flux}

A neutrino that takes a share $z$ of its parent's energy has the spectrum $R(E/z)/z$.
Summing these by flavor over all decays, propagating them to Earth [\equ{earth}], and dividing by the flux of all flavors without cooling gives $\mathcal{F}_\alpha$.
Below $E_c$, the composition is that of pion decay.
Above it, the neutrinos from muon decay drop out, which leaves $(0:1:0)_{\rm S}$ and lowers the flux.
Above about $12\,E_c$, the $\nu_\mu$ from pion decay drop out too, which steepens the spectrum.
A tail of $\nu_\mu$ from kaon decays, a few percent of the flux without cooling, lasts up to about $900\,E_c$.

%%%%%%%%%%%%%%%%%%%%%%%%%%%%%%%%%%%%%%%%%%%%%%%%%%%%%%%%
\subsection{Detecting cooling}

Figure~\ref{fig:cooling} shows how strongly the telescopes would exclude a source without cooling.
For the flare suppressed below 30~TeV, kaon decays make half or more of the flux above 30~TeV when $E_c$ is below about 1~TeV, so there its result rests on our assumed number of kaons per pion.

%%%%%%%%%%%%%%%%%%%%%%%%%%%%%%%%%%%%%%%%%%%%%%%%%%%%%%%%
%%%%%%%%%%%%%%%%%%%%%%%%%%%%%%%%%%%%%%%%%%%%%%%%%%%%%%%%
\section{Further results}
\label{app:further}

This appendix shows three results to which the main text refers: how the tests grow as the shower thresholds fall, how they depend on the spectrum of NGC~1068, and how the modeling choices change them.

%%%%%%%%%%%%%%%%%%%%%%%%%%%%%%%%%%%%%%%%%%%%%%%%%%%%%%%%
\subsection{The shower threshold}

Figure~\ref{fig:threshold_dchi2} shows how the tests of muon damping, neutron decay, and a composition with no $\nu_\tau$ at Earth grow as the shower thresholds of the water telescopes fall (Sec.~\ref{sec:results_threshold}), for NGC~1068 and for the 2014--15 flare of TXS~0506+056.
A composition with no $\nu_\tau$ at Earth stays within the 68\%~C.L. region at every threshold, for both sources.
With all systematic uncertainties, each $\Delta\chi^2$ is at most about a fifth smaller than with statistical ones only, so the measurements are limited by the number of showers rather than by the uncertainties of the responses.

%%%%%%%%%%%%%%%%%%%%%%%%%%%%%%%%%%%%%%%%%%%%%%%%%%%%%%%%
\subsection{NGC~1068's model spectra}

Figure~\ref{fig:model_spectra} compares how well the telescopes could measure the flavor composition of NGC~1068 for each of its four spectra (Sec.~\ref{sec:sources}).
With all eight telescopes, the 68\%~C.L. interval of the $\nu_\mu$ fraction at Earth is 0.16--0.64 for the power law and 0.16--0.59 for the power law with a cutoff, but 0.21--0.48 and 0.21--0.49 for the disk-corona and torus-wind models, which also rule out neutron decay at 95\%~C.L.
The two models are measured more precisely because they put more of their neutrinos at tens of TeV, where showers have less background.
A rough measure of the weight of the showers in the fit, the sum over shower bins of the squared signal divided by the background, is 5 for the power law, 8 for the power law with a cutoff, 39 for the torus-wind model, and 68 for the disk-corona model.
In addition, only the normalization of the two models is free in the fit, whereas the power laws also leave free their index and, for one of them, the energy of the cutoff.

The torus-wind model is tuned to IceCube's best fit as \Ref~\cite{Inoue:2022yak} draws it, a factor of 1.57 below its published value.
This factor is close to 1.60, the number of erg in a TeV, as if the flux in TeV had been drawn on an axis in erg (our reading).
We raise the model by this factor, which brings it to within 7\% of the version in \Ref~\cite{Schumacher:2025qca}.

%%%%%%%%%%%%%%%%%%%%%%%%%%%%%%%%%%%%%%%%%%%%%%%%%%%%%%%%
\subsection{Modeling choices}

Figure~\ref{fig:variants} shows how each of the 22 alternatives of Sec.~\ref{sec:results_robustness} changes the tests of muon damping and neutron decay, \ie, their $\Delta\chi^2$ [\equ{dchi2}], with all eight telescopes.
To see why most of them change these tests so little, we also repeated each test with only the telescope that the alternative modifies.
An alternative changes the result of all eight telescopes only as much as the modified telescope contributes to it, and less if it modifies only the tracks.

For P-ONE, using the volume of its whole array, 0.66~km$^3$, or only that inside its clusters, 0.19~km$^3$, instead of 0.37~km$^3$, changes its own tests nearly in proportion to the volume, but those of all eight telescopes by only about 1\%, because P-ONE contributes little to them.
Reading TRIDENT's published effective areas as the sum of those of neutrinos and antineutrinos, instead of their average, halves the neutrinos that it detects and, with them, its own tests, but lowers those of all eight telescopes by at most about 11\%.
Halving P-ONE's effective area for tracks, instead, lowers its own tests by at most 12\%, and doubling NEON's raises its own by at most 26\%, because tracks measure mainly the $\nu_\mu$ flux, while the information on the other flavors comes from showers.
Multiplying the atmospheric muons of P-ONE, TRIDENT, NEON, HUNT, and IceCube-Gen2 by three or by one third changes their tests by at most 1.4\%, because muons make up at most about 1\% of their shower backgrounds.
The six alternatives for IceCube's own response change the tests of all eight telescopes by at most 2\%, because IceCube alone leaves the composition unconstrained.

The alternatives that matter most replace the shower pointing of P-ONE and HUNT, which we take from KM3NeT/ARCA, with the wider pointing of TRIDENT or of IceCube.
With HUNT alone, the tests for NGC~1068 then fall to 35--45\% or to 10--15\% of their value, respectively.
Since HUNT dominates the measurement, the tests of all eight telescopes fall too.

\FloatBarrier

% \bibliography{refs}

\end{document}